\documentclass[11pt]{article}
\usepackage[T1]{fontenc}
\usepackage[utf8]{inputenc}
\usepackage{mathptmx}
\usepackage[letterpaper,margin=1in]{geometry}
\usepackage{graphicx,float,placeins,needspace}
\usepackage{longtable,array,calc}
\usepackage{ragged2e}
\usepackage{xurl}
\usepackage[colorlinks,allcolors=blue]{hyperref}
\usepackage{titlesec}
\usepackage{microtype}

\titleformat{\section}{\Large\bfseries}{\thesection}{0.6em}{}
\titleformat{\subsection}{\normalsize\bfseries}{\thesubsection}{0.6em}{}
\titleformat{\subsubsection}{\normalsize\itshape}{\thesubsubsection}{0.6em}{}
\titlespacing*{\section}{0pt}{1.3em}{0.35em}\titlespacing*{\subsection}{0pt}{1em}{0.2em}\titlespacing*{\subsubsection}{0pt}{0.8em}{0.1em}
\title{\bfseries Schemas of Suspicion: Human assertions of suspicious behavior on Reddit}
\author{Emily Porter\textsuperscript{1}, Jelani Ince\textsuperscript{2}, Zack Almquist\textsuperscript{2}, and Emma Spiro\textsuperscript{1}\\[0.6em]
\normalsize \textsuperscript{1}Information School, University of Washington, Seattle, WA, USA\\
\normalsize \textsuperscript{2}Department of Sociology, University of Washington, Seattle, WA, USA}
\date{}

\begin{document}
\maketitle
\begin{abstract}
\noindent Inauthentic accounts have been used across social media platforms to spread disinformation, commit fraud, and exploit socio-cultural tensions. While detection efforts have largely centered on automated bot accounts, human-controlled inauthentic accounts remain difficult to identify at scale, a growing challenge as generative AI becomes increasingly good at mimicking human behavior. Yet little is known about how users on these platforms recognize inauthentic accounts. This study examines how Reddit users evaluate the authenticity of other accounts via r/TheseFuckingAccounts, a subreddit devoted to identifying suspicious accounts across the platform. Drawing on theories of identity signaling and interpersonal deception, we qualitatively coded 1,948 accounts named in 495 posts, developed a 36-item taxonomy of user-perceived inauthentic behaviors in three categories (content, platform engagement, and self-presentation practices), leveraging machine learning to examine how these practices relate to account suspension across four subreddits. We find that only about half of the accounts called out by users had been suspended at the time of data collection, and that the signals users relied on varied within and across subreddits, with no single behavioral archetype delineating deceptive accounts. Our findings point to a misalignment in the way platforms and users evaluate authenticity, underscoring the limitations of platform-wide moderation strategies and the value of transparency and platform affordances that enable community-driven evaluations of authenticity.

\end{abstract}

\section{Introduction}\label{sec:1}

Social media platforms serve as a space for individuals to connect with communities that share similar identities or cultural practices and engage in information exchange (\hyperlink{ref:7}{Brock, 2020}; \hyperlink{ref:42}{Marwick, 2013}; \hyperlink{ref:52}{Papacharissi, 2011}). Identity-crafting on social platforms--an essential component of community assimilation in digital spaces--is a process that relies on characterizing the self via social, cultural, emotional, and physical aspects, beliefs, and experiences in ways that align with the broader community (\hyperlink{ref:7}{Brock, 2020}). However, the rich affordances for identity expression on digital platforms, like choosing a username, also create vulnerabilities and opportunities for deceptive behavior. While not all deception on social platforms can be considered malicious (\hyperlink{ref:28}{Goffman, 1959}; \hyperlink{ref:30}{Guo et al., 2021}), fake accounts with harmful or misleading intentions have been discovered across virtually all social media platforms (\hyperlink{ref:2}{Arif et al., 2018}; \hyperlink{ref:49}{Mueller, 2019}; \hyperlink{ref:51}{Ong \& Cabañes, 2018}). Deceptive social media accounts are known to have contributed to far-reaching, real-world impact on social beliefs, encouraged hazardous health practices, and in some cases led to financial ruin or even death (\hyperlink{ref:27}{Goel et al., 2018}; \hyperlink{ref:35}{LaCapria, 2016}; \hyperlink{ref:37}{Loomba et al., 2021}).

Our understanding of deceptive accounts on social media platforms is largely based on more easily detectable deceptive actors in the form of automated accounts (bots) (\hyperlink{ref:58}{Saeed et al., 2022}; \hyperlink{ref:71}{Van Der Walt \& Eloff, 2018}). Bots are automated accounts programmed to behave in specific ways and designed to engage with a platform as a user would such as posting content, liking posts or sharing content (\hyperlink{ref:21}{Ferrara et al., 2016}). In comparison to human-mediated accounts--accounts run or managed primarily by human users--bots have been relatively easy to identify even when programmed to mimic human behavior (\hyperlink{ref:9}{Chavoshi \& Mueen, 2018}; \hyperlink{ref:56}{Pozzana \& Ferrara, 2020}). Yet, advances in generative AI have made it both easy and inexpensive to produce seemingly socially fluent and varied persona-consistent behavior (\hyperlink{ref:47}{Mei et al., 2024}; \hyperlink{ref:29}{Goldstein et al., 2023}). As behavioral characteristics of AI accounts begin to converge with their human counterparts, automated systems increasingly fail to distinguish between the two (\hyperlink{ref:74}{Yang \& Menczer, 2024}). As AI moves toward a more human-like style of automated account it is critical to acknowledge human-mediated fake accounts continue to present challenges in detection and understanding of deceptive behaviors on social platforms (\hyperlink{ref:58}{Saeed et al., 2022}; \hyperlink{ref:71}{Van Der Walt \& Eloff, 2018}).

Human-mediated accounts often exploit complex and dynamic expressions of identity, such as linguistic style, content, meaning-making, and general engagement style simultaneously, curating different personas to manipulate target populations (\hyperlink{ref:51}{Ong \& Cabañes, 2018}; \hyperlink{ref:71}{Van Der Walt \& Eloff, 2018}). For example, Jenna Abrams, a right-wing account run by Russian operatives on the platform X (formerly Twitter) amassed nearly 70,000 followers over three years posing as a woman in the U.S. The account mixed negative political messaging about the left with posts about personal identity or topically unrelated information, remaining embedded in the community for an extensive period of time without detection (\hyperlink{ref:73}{Xia et al., 2019}). Previously covert operations of this type demanded sustained human labor which limited the number of accounts an individual could run (\hyperlink{ref:51}{Ong \& Cabañes, 2018}). AI-mediated accounts remove much of that constraint, allowing complex human-seeming accounts to be replicated at scale (\hyperlink{ref:1}{Anthropic, 2026}). As human and AI behavior in digital spaces begins to converge, understanding how users recognize deceptive human-mediated accounts and the ways these indicators are used to police community boundaries is becoming increasingly important for the future of trust and safety on social platforms.

Assessing authenticity is not simply a matter of identifying whether an account adheres to platform terms and conditions or community rules; rather it is the socially constructed appraisal of identity (\hyperlink{ref:3}{Banet-Weiser, 2021}; \hyperlink{ref:55}{Pinch et al., 2025}). Authenticity is the enactment of in-group knowledge and behavior in ways expected by community members with a shared identity (\hyperlink{ref:7}{Brock, 2020}; \hyperlink{ref:53}{Peterson, 2005}). Evaluation of authenticity requires observers to be intimately familiar with the culture, norms, and expected behaviors within that particular community, creating a sort of socio-cultural domain expertise which contextualizes the expectations for identity performance (\hyperlink{ref:7}{Brock, 2020}; \hyperlink{ref:60}{Smaldino et al., 2018}). In 2014 Black feminists on Twitter uncovered a campaign in which members of the alt-right attempted to generate negative attention by posing as members of the Black feminist community. Behaviors exhibited by the faux Black feminists were at odds with the cultural expectations and norms within that community. These fake accounts quickly became obvious to women within the community, as they leveraged Black stereotypes and contrived vernacular to appear genuine (\hyperlink{ref:31}{Hampton, 2019}). However, cultural expertise does not always guarantee detection. Social identity theory for example holds that people derive self-esteem from favorable comparisons between their own group and the out-group (\hyperlink{ref:70}{Tajfel, 1982}). Unlike the failures of identity performance exhibited by the faux Black feminists, Abrams leveraged intergroup comparison, affirming the in-group and denigrating the out-group to earn support and trust from community members and remain undetected.

While inauthenticity might be a valuable marker of deception, social platforms have come to rely predominantly on automated moderation systems (\hyperlink{ref:25}{Gillespie, 2019}) or reporting systems that privilege platform-defined, generalized, interpretations of authentic behavior and community harm (\hyperlink{ref:12}{Crawford \& Gillespie, 2016}). In response, some users have appropriated existing platform affordances creating an alternative mechanism for user agency in the evaluation of inauthentic accounts. r/TheseFuckingAccounts\footnote{https://www.reddit.com/r/TheseFuckingAccounts/}--a subreddit dedicated to ``calling out'' or explicitly naming inauthentic accounts found across Reddit--is one such space. Users in this community crowdsource and archive evidence of identity-performance failures, creating an alternative modality of boundary policing, which supplements platform moderation strategies. Though this practice depends on an affordance the platform has narrowed as of 2025 (\hyperlink{ref:64}{Reddit, 2025b}), historically Reddit's aggregated post and comment profile view allowed for broad visibility of an individual's account behavior across subreddits.

How then do social media users evaluate expressions of (in)authentic identity? What violations of cultural norms and expected behaviors provide strong evidence for accounts that don't belong? How do users respond to suspected inauthenticity in their own communities? These are critical questions to answer, not only to better understand identity and (in)authenticity online, but also to improve the safety of online information environments and limit the harms posed by deceptive behavior.

This study responds to these questions by investigating user discussions on r/TheseFuckingAccounts, a Reddit community (known as a subreddit) dedicated to identifying and discussing suspected inauthentic accounts on Reddit. We ask how Reddit users identify human-mediated accounts they believe to be inauthentic addressing three key research questions: (1) What behavioral practices on Reddit trigger suspicions of inauthenticity by other users? (2) How do user-defined characteristics of inauthentic accounts align with platform suspension outcomes of accounts deemed suspicious? (3) How do these practices differ across subreddits? Understanding what identifiers users perceive as indicators of (in)authenticity within separate sub-communities or subreddits as well as across the larger platform is crucial for maintaining a trustworthy digital environment and enhancing user safety.

Centering user perspectives of deception, this research contributes to the literature in four ways. First, it provides an empirical basis for understanding how users on Reddit evaluate deceptive identity and police community boundaries as a collective, archived practice. Second, it introduces a taxonomy of user-perceived inauthentic behaviors divided into three categories: content practices, platform engagement practices, and self-presentation practices. This 36-item taxonomy lays the groundwork for comparing user-defined markers of inauthenticity within and across Reddit communities and for detection methods informed by socio-cultural domain expertise of community members. Third, it identifies potential misalignment in the way platforms and users evaluate authenticity, finding that only about half of the accounts called out as inauthentic by users had been suspended by the time of data collection. Fourth, it demonstrates that social signals users rely on to evaluate authenticity are contextually embedded, varying within and across subreddits with no single behavioral archetype delineating deceptive accounts. Taken together these findings underscore the limitations of platform-wide moderation strategies, and the value of transparent affordances that enable community-driven measures for ensuring user safety.

\section{Background}\label{sec:2}

\subsection{Identity Signaling as Digital Domain Expertise}\label{sec:2.1}

Social signals--patterns of speech, or clothing style for example--are symbolic markers of social identity (\hyperlink{ref:42}{Marwick, 2013}). Critical to the identity-crafting process, these socio-cultural practices simultaneously communicate one's identity performance and preserve boundaries between social groups while cultivating trust between in-group members (\hyperlink{ref:7}{Brock, 2020}; \hyperlink{ref:18}{Donath, 2007}; \hyperlink{ref:61}{Subrahmanian et al., 2021}). Individuals use social signals to justify their presence in a space; when the signals match the performative expectations for group membership, it confirms the individual's identity as a group member (\hyperlink{ref:6}{Burgoon \& Hubbard, 2005}; \hyperlink{ref:18}{Donath, 2007}; \hyperlink{ref:28}{Goffman, 1959}). Negotiating identity on digital platforms requires users to engage in the exchange of information, creating an interactive performative space and salient in-group/out-group dynamics (\hyperlink{ref:7}{Brock, 2020}; \hyperlink{ref:54}{Phadke \& Mitra, 2020}). Because individuals on social media are not physically interacting, alternative modes of signaling must be used to evaluate social performance and establish trust (\hyperlink{ref:18}{Donath, 2007}; \hyperlink{ref:48}{Moser et al., 2017}). In online spaces, socio-cultural signifiers used to derive meaning or indicate membership can take on the form of profile images, hashtags, memes, post content, and linguistic cues (\hyperlink{ref:7}{Brock, 2020}).

Many scholars view the construction of identity through self-presentation and interaction with others on social media as a well-established but dynamic digital practice that arises through the act of social signaling (\hyperlink{ref:18}{Donath, 2007}; \hyperlink{ref:43}{Marwick \& boyd, 2011}; \hyperlink{ref:52}{Papacharissi, 2011}), one in which the performative and comparative nature of identity is reimagined, and continually negotiated, in a digital context (\hyperlink{ref:7}{Brock, 2020}; \hyperlink{ref:42}{Marwick, 2013}). This has led to a reliance on multimodal displays of identity performance, with many signals performed and evaluated simultaneously (\hyperlink{ref:7}{Brock, 2020}; \hyperlink{ref:22}{Florini, 2014}). Displays of identity also shift over time. As communities adopt new ways of performing identity or give new meaning to previously identifying behaviors, performative practices and expectations co-evolve (\hyperlink{ref:76}{Zhang et al., 2017}), resulting in a type of socio-cultural domain expertise for community insiders. Fluency in the current social signaling patterns--such as proven understanding of a new slang term--reveals active insider membership (\hyperlink{ref:7}{Brock, 2020}). It is this ever-changing performative rhythm that creates a unique evaluative mechanism for making determinations about the boundaries of shared identity, and what it means to be authentic in a digital community.

\subsection{Deception and Social Media}\label{sec:2.2}

Interpersonal Deception Theory (IDT) posits that deceptive communication is a dynamic multimodal process which is relational and contextual in nature (\hyperlink{ref:5}{Buller \& Burgoon, 1996}). According to IDT ``deception occurs when communicators control the information contained in their messages to convey a meaning that departs from the truth as they know it'' (\hyperlink{ref:5}{Buller \& Burgoon, 1996}, p. 205). Not limited to messages in the literal sense, deception is a communicative practice across the many channels through which information is conveyed, including social, verbal, and physical cues that influence what deceptive behaviors can take place and how they are interpreted at each point (\hyperlink{ref:5}{Buller \& Burgoon, 1996}; \hyperlink{ref:6}{Burgoon \& Hubbard, 2005}).

Because modes of deception are not universal, individuals rely on ``expectancy violations'' to make determinations about deception (\hyperlink{ref:6}{Burgoon \& Hubbard, 2005}). In their work on cross-cultural deception, \hyperlink{ref:6}{Burgoon and Hubbard} (\hyperlink{ref:6}{2005}) found that individuals make determinations about the possibility of deception by drawing on cultural expectations for identity performance and whether the performance reflects or violates expectations for membership as determined by cultural insiders. This dynamic is also present on social media where community insiders can leverage their socio-cultural domain expertise as a tool for gauging whether social expectations for identity performance have been violated, and alert group members to the possibility of deception (\hyperlink{ref:31}{Hampton, 2019}).

Deception on social media takes many forms, from financial scams aimed at persuading individuals directly (\hyperlink{ref:13}{Cross \& Layt, 2022}; \hyperlink{ref:19}{Dynel \& Ross, 2021}) to disinformation campaigns (\hyperlink{ref:68}{Starbird et al., 2023}) that can destabilize broader social institutions through targeted discourse (\hyperlink{ref:67}{Rid, 2020}). One of the most widely publicized cases of deception on these platforms at scale can be traced back to Russian operations during the 2016 U.S. presidential election cycle. In 2017 several social media companies discovered that their platforms had been co-opted by Russian agents of disinformation. The Internet Research Agency, a private marketing firm linked to the Kremlin, was discovered to have created thousands of fake profiles across different social media sites in an attempt to encourage political polarization, amplify specific narratives, sow social division, and undermine trust in democratic institutions such as mainstream journalism (\hyperlink{ref:4}{Bastos \& Farkas, 2019}; \hyperlink{ref:15}{DiResta et al., 2019}; \hyperlink{ref:67}{Rid, 2020}). Employing digital marketing tactics, deceptive users quietly embedded themselves into socio-cultural spaces online such as Facebook, Twitter, Tumblr, and Reddit while posing as authentic users. Agents of disinformation developed a variety of deceptive identities to target specific communities. Many of these identities were active for almost two years (from 2015 to 2017) before they were discovered; with some accounts becoming prolific content creators or political ``influencers'' referenced by mainstream media outlets and acquiring thousands of followers (\hyperlink{ref:16}{DiResta et al., 2018}; \hyperlink{ref:73}{Xia et al., 2019}). Prior work by \hyperlink{ref:50}{Neill Hoch} (\hyperlink{ref:50}{2020}) also found that IRA agents on Tumblr used cultural content created by in-group members on other platforms to legitimize their identities, appropriating the target community's social signaling patterns without having to perform membership organically. To date, the limited deception research on Reddit has largely focused on detection mechanisms, cross-platform coordination, behavioral descriptions of IRA datasets released by the platform, or sharing off-platform experiences (\hyperlink{ref:19}{Dynel \& Ross, 2021}; \hyperlink{ref:38}{Lukito, 2020}; \hyperlink{ref:58}{Saeed et al., 2022}; \hyperlink{ref:75}{Zannettou et al., 2019}). Less attention has been paid to how human users perceive deceptive practices on Reddit, how cultural domain expertise might be used to evaluate (in)authenticity, how expectations function as a form of social gatekeeping, or how users' intuitions about deceptive accounts align with platform enforcement.

\subsection{Reddit and Community Moderation}\label{sec:2.3}

Reddit is a social discussion platform used to aggregate information and cultivate discussion around particular topics within communities known as subreddits. A number of platform features contribute to making Reddit an informationally rich site for studying deception. Both broad sitewide policies and localized subreddit rules allow users to engage in behaviors that might obfuscate their authenticity. For example, Reddit policies do not explicitly ban copying and pasting unless a user is mass posting or repeatedly sharing old posts to raise their karma, a form of social clout accrued on the platform (\hyperlink{ref:63}{Reddit, 2025a}). Accounts can therefore recycle posts copied and pasted from others without consequence, provided it remains within policy bounds (\hyperlink{ref:65}{Reddit, 2026}). The platform also has complex moderation dynamics. At the subreddit level, community moderators are users that volunteer to moderate the content and behavior of their chosen community according to the rules established by that subreddit (\hyperlink{ref:24}{Gibson, 2019}; \hyperlink{ref:41}{Matias, 2019}) and what counts as a rule violation varies widely across communities (\hyperlink{ref:32}{Haythornthwaite, 2023}). At the time this research was conducted the majority of the content and account filtering was conducted by community moderators (77\%) as opposed to the Reddit-level administrators (23\%) (\hyperlink{ref:62}{Reddit, 2024}). While administrators, moderators, and even users are allowed to report content or individuals manually, only administrators have the power to suspend users individually, though the majority of account suspensions are conducted through automatic means (\hyperlink{ref:62}{Reddit, 2024}).

r/TheseFuckingAccounts is a subreddit dedicated to individual users, rather than moderators or administrators, exposing inauthentic accounts operating on Reddit. Drawing users from communities across the platform, r/TheseFuckingAccounts allows users to address and discuss issues related to spam, fake accounts, bots, and other forms of inauthentic activity on the platform. Community members share examples of suspicious accounts they\textquotesingle ve encountered in other subreddits, discuss strategies for identifying and dealing with such accounts, and report any patterns or trends they observe to other users. r/TheseFuckingAccounts encourages users to take notice of potentially deceptive behaviors exhibited in other subreddits and share information as a means of protecting Reddit users, preserving community trust, and maintaining platform integrity, making it a promising setting to study user-defined suspicious behaviors on the platform.

\section{Methods and Data}\label{sec:3}

\subsection{Data Collection}\label{sec:3.1}

17,631 posts from r/TheseFuckingAccounts were systematically collected using the programming language Python. The data span from the first available post on the subreddit beginning December 21, 2014 through December 31, 2022 and were sourced from Reddit ``file dumps''--files of posts scraped from Reddit prior to the current API restrictions (\hyperlink{ref:69}{stuck\_in\_the\_matrix et al., 2025}). These are a ``point in time'' capture of Reddit posts and associated metadata which typically occur a few days after creation. Posts without available text (such as deleted posts) were excluded from the dataset, but otherwise the data represents a comprehensive set of posts. To focus on questions related to authenticity in human-like accounts, posts mentioning ``bots'' were removed, resulting in a final dataset of 7,982 posts spanning eight years.

\needspace{8\baselineskip}
{\small\renewcommand{\arraystretch}{1.25}\setlength{\tabcolsep}{5pt}
\noindent\begin{tabular}{|>{\raggedright\arraybackslash}p{\dimexpr 0.130\linewidth-2\tabcolsep-1.25\arrayrulewidth\relax}|>{\raggedright\arraybackslash}p{\dimexpr 0.470\linewidth-2\tabcolsep-1.25\arrayrulewidth\relax}|>{\raggedright\arraybackslash}p{\dimexpr 0.200\linewidth-2\tabcolsep-1.25\arrayrulewidth\relax}|>{\raggedright\arraybackslash}p{\dimexpr 0.200\linewidth-2\tabcolsep-1.25\arrayrulewidth\relax}|}
\multicolumn{4}{@{}l@{}}{\phantomsection\label{tab:1}\textbf{Table 1.} \emph{Sampling Overview}}\\[1pt]
\hline
\textbf{Sample Name} & \textbf{Sample Source} & \textbf{Number of Posts in Sample} & \textbf{Number of Accounts Extracted} \\
\hline
AR & Posts in r/TheseFuckingAccounts reporting suspected deceptive accounts in r/AskReddit & 60 & 192 \\
\hline
BPT & Posts in r/TheseFuckingAccounts reporting suspected deceptive accounts in r/BlackPeopleTwitter & 66 & 404 \\
\hline
MI & Posts in r/TheseFuckingAccounts reporting suspected deceptive accounts in r/mildlyinteresting & 60 & 304 \\
\hline
POL & Posts in r/TheseFuckingAccounts reporting suspected deceptive accounts in r/politics & 59 & 330 \\
\hline
NC & Random sample of 250 posts excluding mentions of ``copy'' and ``paste'' from r/TheseFuckingAccounts & 250 & 718 \\
\hline
\multicolumn{2}{|l|}{\textbf{Total}} & \textbf{495} & \textbf{1,948} \\
\hline
\end{tabular}}\par\vspace{6pt}

From the final corpus of posts we drew five samples for analysis (\hyperref[tab:1]{Table 1}). Four samples consist of posts reporting deceptive accounts in specific subreddits. Two subreddits, r/BlackPeopleTwitter (5.7 million subscribers) and r/politics (8.4 million subscribers), were selected based on topics that have been heavily targeted by inauthentic accounts on other platforms (\hyperlink{ref:0}{Addawood et al., 2019}; \hyperlink{ref:23}{Freelon et al., 2020}). Two others, r/AskReddit (42.8 million subscribers) and r/mildlyinteresting (22.4 million subscribers) were chosen from the top ten most frequently mentioned subreddits across the r/TheseFuckingAccounts corpus to serve as general interest baselines. Posts mentioning more than one of these subreddits were excluded so that each sample would be distinct. All remaining eligible posts mentioning the selected subreddits were collected. The resulting post counts are as follows: r/AskReddit (\textbf{AR}, \emph{n}=60), r/BlackPeopleTwitter (\textbf{BPT}, \emph{n}=66), r/mildlyinteresting (\textbf{MI}, \emph{n}=60), r/politics (\textbf{POL,} \emph{n}=59), for a total of 245 posts. Additionally, all posts used in the sample were made from different user accounts.

Copy-and-paste behavior appeared frequently across the corpus. Because content recycling like copy-and-pasting is a well-established information manipulation technique (\hyperlink{ref:14}{Dash et al., 2025}; \hyperlink{ref:34}{Keller et al., 2017}; \hyperlink{ref:72}{Vishnuprasad et al., 2024}) its prevalence risked obscuring other indicators or sets of indicators users rely on to make determinations about deception in the data. To combat this we drew a fifth random sample of 250 posts excluding any mention of the terms ``copy'' or ``paste''. This ``non-copy-and-paste'' sample is referred to as \textbf{NC} (\emph{n}=250) within this document. \hyperref[tab:1]{Table 1} shows the number of posts per subreddit extracted as well as the number of accounts extracted. For cases where multiple accounts were present within a single post, accounts were coded individually since posters typically specified which behaviors belong to which accounts and associated subreddit on a per-account basis. In total, 495 posts containing 1,948 accounts were used for analysis.

\subsection{Codebook for Classifying Suspicious Behaviors}\label{sec:3.2}

To develop the codebook, we drew a random sample of 50 posts from the corpus and an additional 50 posts excluding any mention of `copy' or `paste'. These 100 posts were coded for emerging themes using an inductive open-coding approach informed by Grounded Theory (\hyperlink{ref:26}{Glaser \& Strauss, 1967}) and were not used in the final analysis. The resulting codebook (\hyperref[app:A]{Appendix A}) contains 36 codes categorizing the suspicious behavioral signals highlighted by users.

Account outcome--whether it was suspended or remained active at the time of data collection--was included as a code to further understand how user intuition aligns with suspension decisions. Outcome was used as a target variable for account comparison and not included in the model as part of the behaviors examined. Interactive frequency and mode of interaction appear as a single code since the data consistently indicated it was not post or comment frequency alone that prompted accusations of inauthenticity. Rather, it was instigated by the combination of frequency of platform interaction and the specific way a user engaged in that interaction which could manifest in many different variations. For instance, a new account might repeatedly engage in posting across many different subreddits over the course of an hour. Alternatively, a previously dormant account may suddenly make many short generic comments across multiple posts while including URL links to an online shop.

Though users also have the option to delete their account, deleted accounts were excluded as they are not the primary focus of this study. Interrater-reliability was assessed using Cohen's kappa ($\kappa$ = .63) indicating substantial agreement in rating (\hyperlink{ref:59}{Sim \& Wright, 2005}). It is also worth noting that one coder was familiar with the social and linguistic practices of r/TheseFuckingAccounts, while one was not. Norms for definitions, understanding of the codes, and disagreements were collectively decided during codebook development and application.

It is important to acknowledge that active accounts in this dataset do not necessarily indicate whether a suspicious user is truly authentic or not since it lacks ground truth beyond platform-wide suspensions. Accounts assumed inauthentic by r/TheseFuckingAccounts users may indeed be authentic, or on the other hand, may indicate intricate behavior patterns that are difficult to uncover through automated means. In either case users in r/TheseFuckingAccounts likely consider these accounts to be fraudulent as a result of failing to adhere to the expectations of identity performance in their respective communities.

\subsection{Analytic Approach}\label{sec:3.3}

This research takes a mixed methods approach to analysis. The codebook discussed in \hyperref[sec:3.2]{Section 3.2} was applied to all 1,948 accounts in all 495 posts to better understand the breadth and distribution of suspicious behaviors within and across all five samples (AR, BPT, MI, POL and NC). A quantitative approach was then taken in order to understand how these behaviors impacted the account outcome (active or suspended). The coded posts were analyzed computationally using a gradient-boosted decision tree-based machine learning algorithm (XGBoost) to predict the account outcome (active or suspended). XGBoost responds well to sparse, binary, and high-dimensional data, making it a good candidate for this particular dataset (\hyperlink{ref:10}{Chen and Guestrin, 2016}). SHAP values (SHapley Additive exPlanations) (\hyperlink{ref:40}{Lundberg \& Lee, 2017}) are used to measure how each code in the codebook (\hyperref[app:A]{Appendix A}) shifts the probability an account is still active on the platform. SHAP values were computed with TreeExplainer (\hyperlink{ref:39}{Lundberg et al., 2020}). Shapley Values are calculated for tree ensembles by taking the average of marginal contributions of each feature for all possible permutations of the remaining features providing a more stable estimation of impact than other methods of calculation (\hyperlink{ref:40}{Lundberg and Lee, 2017}). In order to simplify the visual representation of the data and identify any clustering patterns which could identify groups with behavioral similarities between samples, the data was reduced to two dimensional space using Uniform Manifold Approximation and Projection (UMAP) (\hyperlink{ref:46}{McInnes et al., 2018b}). UMAP was selected as the dimensionality reduction algorithm in this case due to its ability to balance local and global data structure and handle sparse data (\hyperlink{ref:45}{McInnes et al., 2018a}). After dimensionality reduction Hierarchical Density-Based Spatial Clustering of Applications with Noise (HDBSCAN) (\hyperlink{ref:8}{Campello et al., 2013}; \hyperlink{ref:44}{McInnes et al., 2017}) was applied to the UMAP output to identify the clusters in each subreddit and the NC sample. HDBSCAN's ability to pick up clusters of varying shapes and densities as well as its ability to determine the number of clusters present without researcher input made it the best option for analysis. Cluster information was then fed back into the XGBoost/SHAP model to extract the high impact codes for determining cluster membership for each subreddit and the NC Sample. Additional information on methods and model evaluation can be found in \hyperref[app:B]{Appendix B}, \hyperref[tab:B.1]{Table B.1}.

\section{Findings}\label{sec:4}

\subsection{Suspicious Practices}\label{sec:4.1}

\noindent\underline{\emph{Section Summary}}\nopagebreak

\begin{figure}[!htbp]
\phantomsection\label{fig:1}
\centering\includegraphics[width=\linewidth]{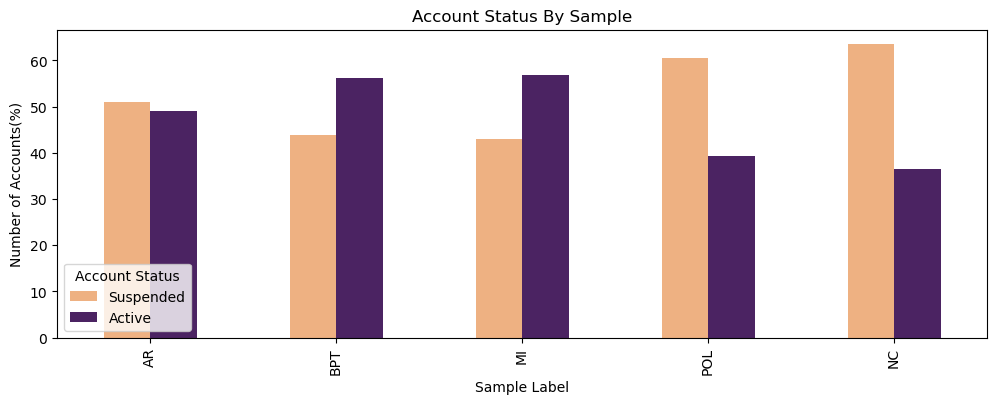}\par
\vspace{5pt}\justifying\footnotesize\noindent \textbf{Figure 1.} Percentage of accounts that are active or suspended per subreddit sample across r/AskReddit (AR), r/BlackPeopleTwitter (BPT), r/mildlyinteresting (MI), r/politics (POL), and the sample excluding copy/paste accounts (NC).\par
\end{figure}

\begin{figure}[!htbp]
\phantomsection\label{fig:2}
\centering\includegraphics[width=\linewidth]{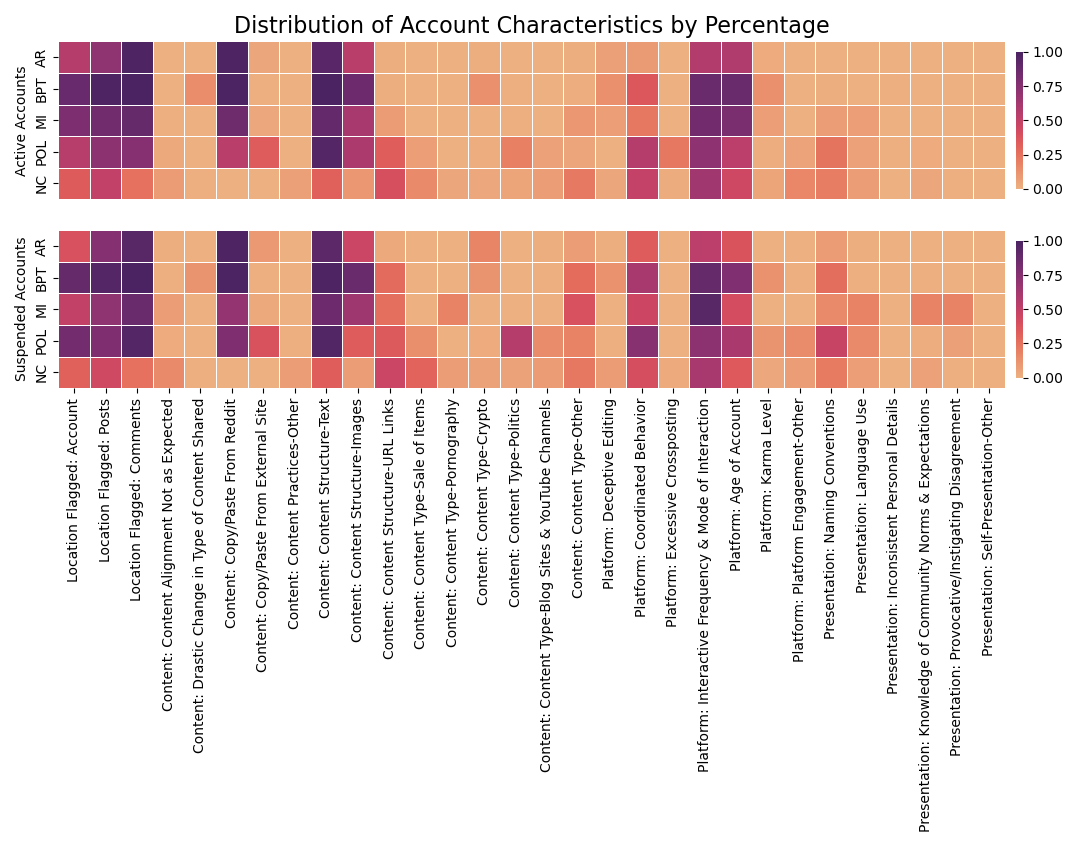}\par
\vspace{5pt}\justifying\footnotesize\noindent \textbf{Figure 2.} A heatmap comparing the percentage of accounts labeled with each code from the codebook across all samples separated by account outcome (active or suspended). Squares are shaded according to the percentage of accounts having a particular code. Darker squares depict higher percentages.\par
\end{figure}

Qualitative coding of posts across all samples indicates r/TheseFuckingAccounts users find a broad range of account behaviors suspicious. These behaviors fall into three categories: content practices, platform engagement practices, and self-presentation practices. Content practices refer to behaviors related to how users select or use post and comment content. Examples include posting content misaligned with a subreddit's focus or abruptly changing the type of content they regularly share. Platform engagement practices encompass behaviors related to how users interact with the platform itself, such as karma level or posting frequency. Self-presentation practices involve how users perform identity from a socio-cultural perspective, including things like naming conventions, knowledge of community norms, or community-specific language use. Together, these three categories capture specific characteristics and behaviors that community members draw on as signals of inauthenticity. \hyperref[fig:1]{Figure 1} captures the total number of active and suspended accounts for each subreddit sample while \hyperref[fig:2]{Figure 2} compares the distribution of different behaviors across all samples, broken down by account status.

\subsubsection{Distribution of active vs suspended accounts}\label{sec:4.1.1}

Comparing account status across all five samples (AR, BPT, MI, POL and NC), We find variation in distribution of account outcomes with BPT (56\% active, 44\% suspended) and MI (57\% active, 43\% suspended) leaning active, POL (39\% active, 61\% suspended) and NC (36\% active, 64\% suspended) leaning suspended, and AR nearly even (49\% active, 51\% suspended). \hyperref[fig:1]{Figure 1} presents the outcomes of accounts that get called out across all samples by r/TheseFuckingAccounts users.

\subsubsection{Location Components of Suspicious Activity}\label{sec:4.1.2}

The ``Location Flagged'' code captures which components of the suspicious account encouraged skepticism about its authenticity. These ``locations'' are the account profile, posts, and comments.\footnote{Because every post analyzed in this work referenced one of these locations, a ``null'' code was not included.} Active and suspended accounts were typically aligned in their flagged locations across all samples, with a few notable exceptions. In POL there is a stark contrast in account-level flagging (profile) between active (55\%) and suspended (83\%) accounts. Meanwhile MI displays the opposite, with account profile-level flagging more common among active accounts (79\%) than suspended accounts (50\%). Comparing NC to BPT we found users seldom cited comment-level evidence of inauthentic activity in NC (25\%), while comments were flagged in every account (100\%) in the BPT sample. One possible explanation is that users can only post images in BPT, leaving comments as the main site of written performance and thus more opportunity for performative failure. However, this hypothesis would benefit from further investigation. POL and BPT exhibit a tendency toward flagging multiple locations per suspicious account, hinting that suspended accounts in these two samples may be more conspicuous in their attempts to deceive.

\subsubsection{Content Practices}\label{sec:4.1.3}

Content practices encompass behaviors related to the topical and structural information that appears in a post or comment. This category includes elements of content structure (e.g., text, images, and URL links), themes in subject matter, and whether the material shared was copied and pasted from elsewhere. While most content practices appear in similar proportions across active and suspended accounts, the copying and pasting of content is one of the most mentioned suspicious practices across all samples (NC excepted as it avoids copy/paste by design). Users on r/TheseFuckingAccounts commonly mentioned content copied and pasted from Redditors' posts and comments, however only POL reveals a high level of copy/paste behavior coming from external websites for both active (33\%) and suspended (38\%) accounts. Image-based content appeared more often in active accounts compared to their suspended counterparts, and was largely absent from the NC sample (10\% for active accounts and 8\% for suspended). As a final observation, political content is flagged as suspicious frequently in POL (19\% for active accounts and 55\% for suspended), suggesting even topically relevant content can trigger community suspicion when it diverges from established expectations.

\subsubsection{Platform Engagement Practices}\label{sec:4.1.4}

Platform engagement practices are behaviors which highlight how a user leverages different affordances of the platform itself, including things like post karma, commenting frequency, or whether a user returns to edit prior posts or comments. Variability in frequency and modes of interaction, such as posting rapidly but never commenting or taking long breaks from the platform and returning only to karma farming subreddits, suggests that the patterns of engagement that produce suspicion are complex and rely on the recognition of interdependent relationships. Coordinated behavior--such as reciprocal commenting between two suspicious accounts across time--plays a prominent role in driving suspicion across both active and suspended accounts in all samples with the exception of active accounts in AR (9\%). Another outlier, crossposting is only seen with any regularity in the suspicious accounts still active in POL (22\% compared to 2\% or less across all other active or suspended samples). Although crossposting is an accepted community norm in r/politics (\hyperlink{ref:66}{r/politics, n.d.}) it appears engaging in this behavior too often is suspicious, but generally does not violate platform or community rules that would lead to suspension.

\subsubsection{Self-Presentation Practices}\label{sec:4.1.5}

Self-presentation practices are distinct in that they rely on more abstract indicators of suspicious behavior. These practices are more closely aligned with social and cultural aspects of identity performance like naming conventions, or not adhering to community norms. Suspended accounts in POL are frequently called out for suspicious naming conventions (47\%). Following a recognizable pattern--generic first name, last name, and number combination (e.g. ``janedoe123'')--most accounts tended toward what is often perceived as generic Anglophone naming conventions (\hyperlink{ref:11}{Crabtree et al., 2023}). Language use, which includes things like the misuse of salient terminology or grammatical failures, was only relevant in three samples: MI, POL, and NC. Failure to follow community norms and deliberate provocation of members, commonly referred to as trolling (\hyperlink{ref:17}{Donath, 1999}), appeared almost exclusively in suspended accounts (MI=18\% and POL=7\%). Less than 1\% of accounts with those characteristics remained active and only appeared in the NC sample. Strikingly, suspicious self-presentation practices are mentioned far less frequently than content or platform engagement practices. Despite their low frequency, suspicious self-presentation practices do occur more often among suspended accounts than active ones.

\subsection{Relationships between Practices and Account Outcome}\label{sec:4.2}

\noindent\underline{\emph{Section Summary}}\nopagebreak

\hyperref[sec:4.2]{Section 4.2} examines the relative influence of each codebook code (hereafter referred to as features) on the likelihood an account remains active. While certain features may appear frequently in the data, it is not necessarily an indicator that they will have the highest impact on predicting the likelihood an account is active or suspended. Cross-sample comparisons are made using the XGBoost model with SHAP values transformed into probability space as outlined in \hyperref[sec:3.3]{Section 3.3}. Output of the model reflects each feature's positive or negative contribution to the overall probability that an account is active. The model achieves reasonably good accuracy\footnote{Detailed information about model metrics and sample comparison can be found in \hyperref[app:B]{Appendix B}, \hyperref[tab:B.1]{Table B.1}.}, indicating a discernible difference in the types of suspicious behavior exhibited by active and suspended accounts.

\begin{figure}[!htbp]
\phantomsection\label{fig:3}
\centering\includegraphics[width=\linewidth]{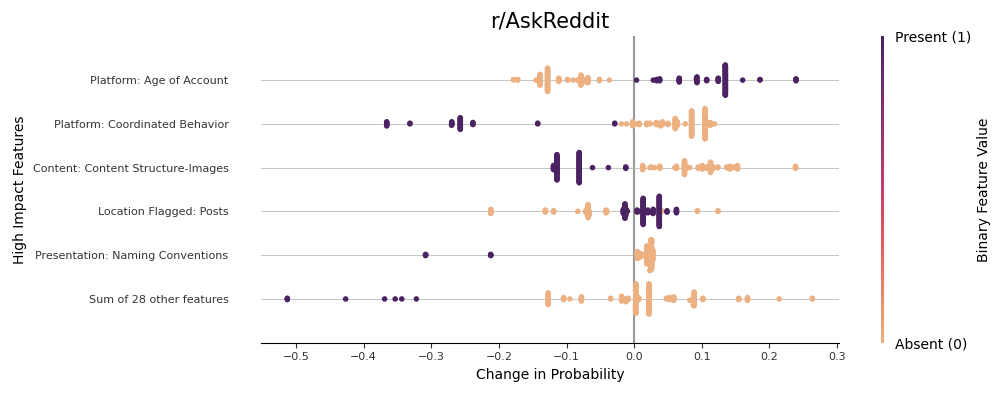}\par
\vspace{5pt}\justifying\footnotesize\noindent \textbf{Figure 3.} A beeswarm plot ranking features by their impact on the predicted probability that an account in r/AskReddit is active rather than suspended. Each dot represents a single account, with darker dots indicating the presence of a feature and lighter dots indicating absence. Only the top five features are shown for readability.\par
\end{figure}

\subsubsection{Impact of Features on Prediction of Active Accounts}\label{sec:4.2.1}

\hyperref[fig:3]{Figure 3} shows each feature\textquotesingle s contribution to the predicted probability that an account in AR is active (the positive class). Interestingly, no single feature appears in the top five across all subreddit samples. Age of accused accounts was the most consistently impactful feature. Although its rank varies, posts citing account age as evidence were more likely to concern accounts that remain active in four of the five samples: AR, BPT, MI, and NC. One interpretation is that newly created accounts, and accounts with long periods of dormancy, can raise user suspicion without triggering automated removal, provided they stay within the bounds of explicit platform and community rules. In r/politics for example, an account that exclusively posts links aligned with a particular ideological perspective may remain active as long as those posts are from approved domains which does not explicitly break community rules, even if broader patterns of engagement--like failing to reply or comment on any posts--raises authenticity concerns among community members.

Coordinated behavior and content structure also emerge as high impact features in AR and BPT. Both subreddits are large, active communities with millions of subscribers and many moderators, which likely contributes to the identification, reporting, and suspension of such accounts. Unsurprisingly, accounts engaging in coordinated behavior are more likely to be suspended in these communities. Content structure, however, impacts the two subreddit samples inversely. Because AR is primarily text-based and restricts visual content, accounts posting images there are likely to be noticed and reported. Although posting imagery is not a direct indicator of inauthenticity, it still captures a failure in expected identity performance (knowledge of what is expected from community members creating posts) and may contribute to the high rate of suspension in this category. Conversely, in BPT, a community centered around image-sharing, accounts are expected to use visual imagery, likely leading to lower rates of suspensions related to sharing imagery, provided it doesn't break any community or platform rules.

Copy-and-paste behavior is common in AR, BPT, MI, and POL--but only presents as high-impact in MI and POL. A key difference between the two is the specific type of copy-paste behavior. For MI, the high-impact copied content comes from within the platform itself (i.e. other posts or comments). We hypothesize that long-standing community members are more likely to recognize internally copied content. Posts and comments on Reddit are also archived, likely leading to higher rates of suspension. In contrast, externally copied content, content originating from outside of Reddit, is the most impactful predictor of active account status in POL. It's possible that this is due to the fact platforms like Reddit are not well-positioned to continuously scan external sites for copied content due to resource requirements (\hyperlink{ref:20}{Engstrom \& Feamster, 2017}). Accounts involved in this behavior likely remain active. This makes externally sourced copy-and-paste or ``recycled'' content from other platforms a particularly effective strategy for inauthentic accounts seeking to construct deceptive identities that are difficult to distinguish without direct human intervention.

\subsection{Behavioral Archetypes}\label{sec:4.3}

\noindent\underline{\emph{Section Summary}}\nopagebreak

While the above analyses give insight into the practices used for identifying deceptive or suspicious accounts, we also wanted to understand how these features might cluster together to produce profiles or archetypes of suspicious behavior. This section expands on \hyperref[sec:4.2]{Section 4.2} by comparing behavioral archetypes within and across each subreddit sample (including NC). Using a dimensionality reduction technique we project the coded dataset into two dimensions, visualizing the result. Findings suggest that suspected inauthentic accounts cluster into multiple distinct subgroups or archetypes within individual subreddits and these archetypes are unique to each subreddit.

\begin{figure}[!htbp]
\phantomsection\label{fig:4}
\centering\includegraphics[width=0.85\linewidth]{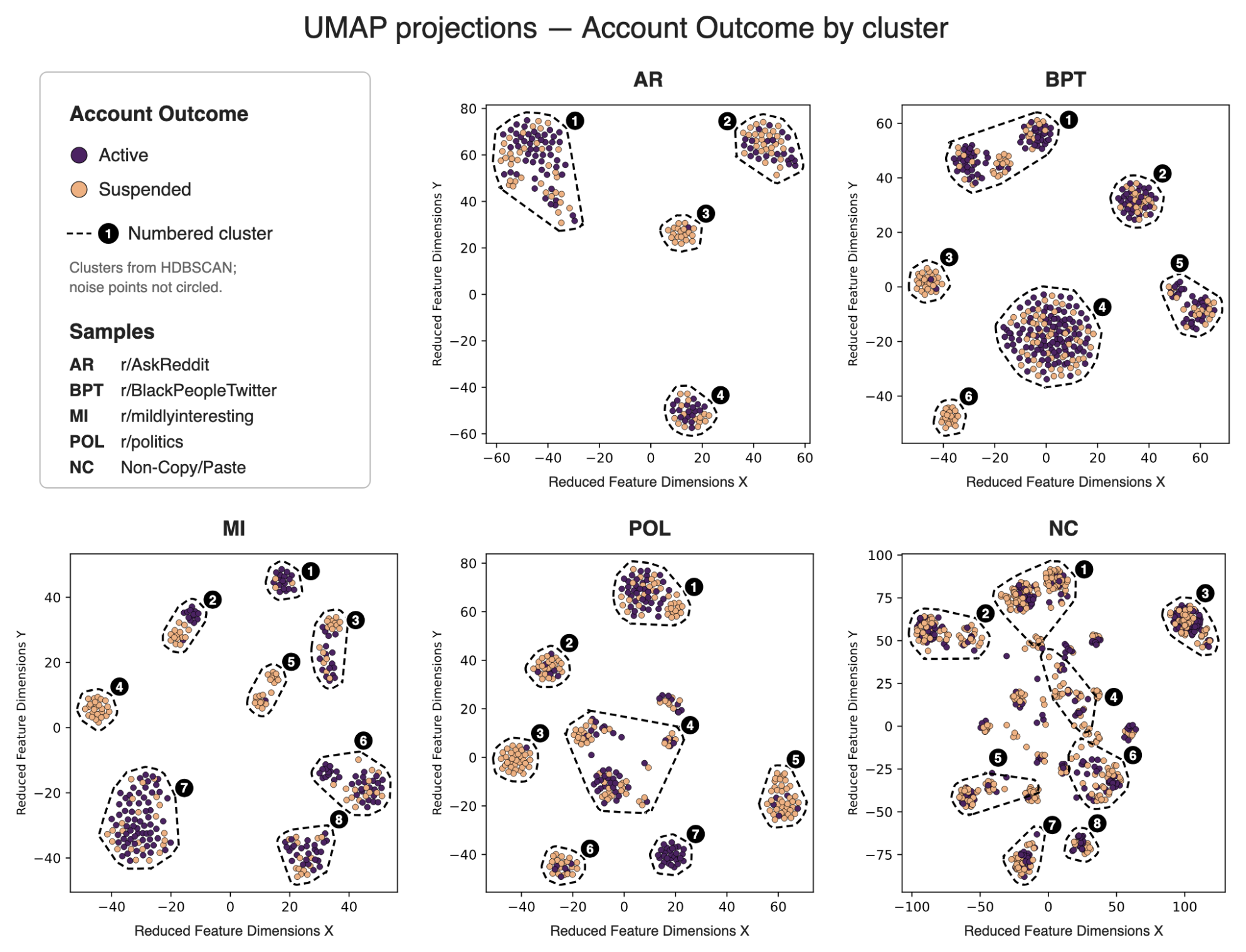}\par
\vspace{5pt}\justifying\footnotesize\noindent \textbf{Figure 4.} The results of HDBSCAN clustering for each sample in two-dimensional space, with accounts colored by outcome.\par
\end{figure}

\subsubsection{Cluster Structure}\label{sec:4.3.1}

AR, MI, and POL exhibit relatively clear separation between clusters, with several clusters composed predominantly of one account outcome, suggesting identifiable behavioral differences between accounts that are suspended and accounts that remain active. In AR (\hyperref[fig:4]{Figure 4}) four clusters are identified, one of which consists almost entirely of suspended accounts. Remaining clusters are more heterogeneous, however, even within these mixed clusters, sub-clustering patterns are evident. Clusters 1 and 2 display moderate internal separation between accounts, with active and suspended accounts concentrated at opposite ends, allowing for some degree of differentiation within the clusters.

BPT and NC present more complex data structures than other samples which can help explain differences in model evaluation scores outlined in \hyperref[app:B]{Appendix B}, \hyperref[tab:B.1]{Table B.1}. Clusters 2 and 4 in BPT (\hyperref[fig:4]{Figure 4}) are characterized by a high level of heterogeneity, relatively evenly interspersed with active and suspended accounts, and lack within-cluster sub-boundaries making separation between active and suspended accounts especially difficult. Like AR, BPT does demonstrate sub-clustering behavior in Cluster 1 with active accounts positioned on either side of suspended accounts--suggesting that even within the same cluster, there are likely slight differences in behavior which cause some accounts to be suspended while similar accounts lacking that behavior remain active.

Compared to the other four samples, NC demonstrates a unique structure as it represents posts that do not refer to copying and pasting and encompasses a broad range of subreddits. This is reflected in the many small, dense, heterogeneous clusters appearing in \hyperref[fig:4]{Figure 4}. These clusters may represent sets of behaviors specific to individual subreddits, each with its own norms and its own inauthentic actors with different aims. However, many NC posts (about 50\%) do not reference a specific subreddit, so this could not be measured directly. BPT and NC depict two different underlying data structures which contribute to the difficulties in separating active and suspended accounts found in the model evaluation (\hyperref[app:B]{Appendix B}, \hyperref[tab:B.1]{Table B.1}).

\subsubsection{Behavioral Profiling}\label{sec:4.3.2}

To better understand the factors driving differentiation among groupings of accounts, we look at feature impact on cluster membership within and across samples using a second XGBoost model with SHAP values (\hyperref[sec:3.3]{Section 3.3}). No single set of behaviors emerges as a universal archetype; instead, each sample contains several clusters with their own behavioral profiles, underscoring the difficulty of establishing a generalized moderation system across communities.

\begin{figure}[!htbp]
\phantomsection\label{fig:5}
\centering\includegraphics[width=\linewidth]{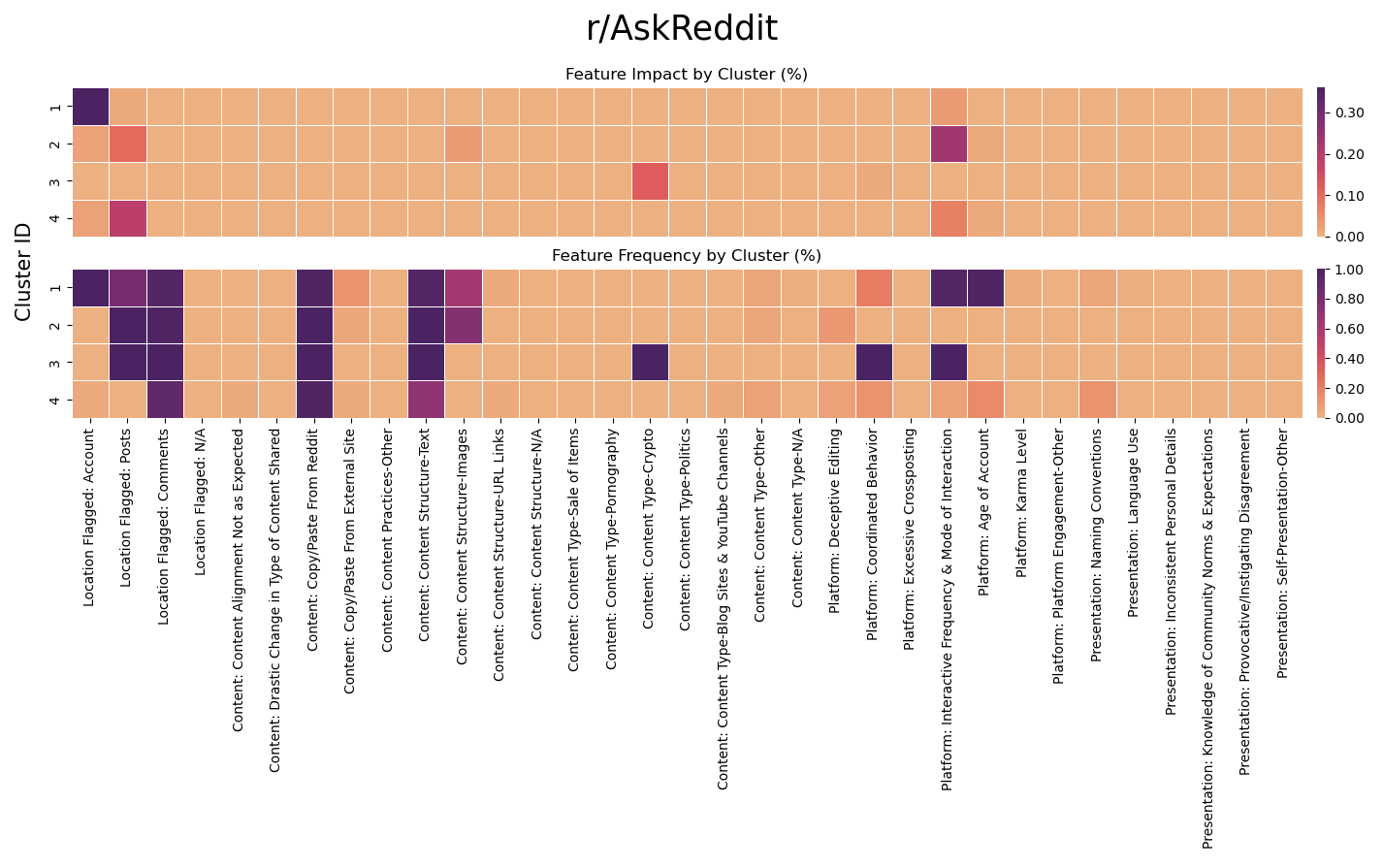}\par
\vspace{5pt}\justifying\footnotesize\noindent \textbf{Figure 5.} The impact of individual features in determining cluster membership (top) compared against the frequency of feature occurrence (bottom) for r/AskReddit. Feature impact displays the percentage change in probability of an account belonging to a specific cluster based on individual features. The absence or presence of a specific feature alongside other features can potentially have just as much or more impact than a single high frequency feature.\par
\end{figure}

\hyperref[fig:5]{Figure 5} compares the features with the greatest impact on cluster membership with those that appear most frequently for AR, revealing that clusters are influenced by sets of behavioral features as well as individual characteristics. For example, accounts in Cluster 3 are typically flagged in both posts and comments, often contain content copied from elsewhere on Reddit, and show high rates of coordinated behavior. Many of these features are also common in other AR clusters but Cluster 3 is unique in that it is the only cluster which contains cryptocurrency content, making this type of content its most powerful differentiating feature. Though this feature is found in two other subreddit samples, BPT (\hyperref[app:D]{Appendix D}, \hyperref[fig:D.1]{Figure D.1}) and NC (\hyperref[app:D]{Appendix D}, \hyperref[fig:D.4]{Figure D.4}), it only impacts cluster membership in AR and BPT. Clusters with the same high impact features also show differences in the frequency of feature occurrence. For instance, Clusters 2 and 4 in AR (\hyperref[fig:5]{Figure 5}) both show that \emph{Location Flagged: Posts} and \emph{Platform: Interactive Frequency \& Mode of Interaction} have an impact on cluster membership. However, it is the absence of \emph{Location Flagged: Posts} in Cluster 4 that drives its distinction from Cluster 2, where this feature is common. Nevertheless, there are some features that span all clusters within particular subreddit samples. In AR (\hyperref[fig:5]{Figure 5}) features like \emph{Location Flagged: Comments}, copy/pasting, and use of text occur in all clusters. Sample-specific overarching behaviors were present across all subreddit samples (\hyperref[app:D]{Appendix D}) suggesting some features characterize the samples as a whole and provide a mechanism for distinguishing general characteristics of suspected accounts \emph{between} subreddits. However, meaningful differentiation between clusters \emph{within} subreddits depends heavily on the combination and contextualization of traits.

The NC sample displays the greatest variation in both feature frequency and impact, as seen in \hyperref[app:D]{Appendix D}, \hyperref[fig:D.4]{Figure D.4}. NC, which is a cross section of several subreddits, has many different small dense clusters with fluctuating levels of heterogeneity. Its underlying structure, variability in feature frequency and impact and recall score of .57 (\hyperref[app:B]{Appendix B}, \hyperref[tab:B.1]{Table B.1}), likely indicates there are particular behavioral markers used to gauge inauthentic behavior that may be unique to particular subreddits and reflect uncaptured cultural understandings in those spaces. For example, Cluster 2 is clustered almost exclusively according to feature absences. BPT, which had a precision score of .67 during model evaluation (\hyperref[app:B]{Appendix B}, \hyperref[tab:B.1]{Table B.1}) also shows a high level of heterogeneity. Where NC's classification difficulties stem from many small dense clusters, the majority of heterogeneity in BPT comes from a single large cluster. Like Cluster 2 in NC, membership in BPT's Cluster 4 is driven largely by feature absences. The absences in both examples are consistent enough among accounts that they appear in their own cluster rather than being dismissed as noise. Clusters defined by absences are important because they point to distinguishing features that users in r/TheseFuckingAccounts did not explicitly describe but that may nevertheless inform their evaluations of other accounts.

In contrast to the examples of heterogeneity found in NC and BPT, several subreddit samples contain clusters composed predominantly or exclusively of suspended accounts. For instance, AR, BPT, MI and POL all contain clusters that are primarily suspended. Each of these clusters displays at least one unique feature that plausibly maps onto automated spam detection and that remains recognizable to users. AR's Cluster 3 for example, is the only cluster with the presence of cryptocurrency content which is generally inconsistent with r/AskReddit content rules and would qualify for autoremoval under `spam'. \hyperref[app:E]{Appendix E}, \hyperref[tab:E.1]{Table E.1} lists the features unique to predominantly suspended clusters, although these are not necessarily the highest-impact features when differentiating clusters. Not every feature occurs in every cluster or at high frequencies as illustrated in the table. We find content emerges as a problematic practice in all four subreddit-specific samples (AR, BPT, MI, and POL). Often easy to detect because of common phrasing and link structures, content types such as cryptocurrency promotion, item sales, along with pornographic material are consistently correlated with suspended-only clusters since they explicitly violate the rules of the respective subreddits in which they were found.

Very few clusters observed in this study appeared to be made up of only active accounts; Cluster 7 in POL (\hyperref[fig:4]{Figure 4}) is one such example. Solely constructed of active accounts, the distinguishing characteristic of this cluster is its tendency towards crossposting (\hyperref[app:D]{Appendix D}, \hyperref[fig:D.3]{Figure D.3}) which involves sharing a post appearing in one subreddit to another subreddit. Unlike some subreddits, crossposting is permitted in r/politics allowing suspected accounts to strategically engage in information-sharing without violating subreddit rules. Although accounts in Cluster 7 are also characterized by the sharing of text, imagery and URL links, their ability to play by the rules like those established by r/politics may explain why these accounts remain active on the platform. However, their frequent use of crossposting exceeds community norms and identifies them as suspicious to other users.

\section{Discussion}\label{sec:5}

Social media platforms are vulnerable to deceptive users who engage in harmful behavior such as disinformation campaigns, trolling and various types of scams (\hyperlink{ref:2}{Arif et al., 2018}; \hyperlink{ref:16}{DiResta et al., 2018}; \hyperlink{ref:36}{Lareki et al., 2023}; \hyperlink{ref:30}{Guo et al., 2021}). Human-mediated deceptive accounts remain particularly elusive for algorithmic moderation strategies because their signals of inauthenticity tend to be more variable than their automated counterparts (\hyperlink{ref:58}{Saeed et al., 2022}; \hyperlink{ref:71}{Van Der Walt \& Eloff, 2018}). Drawing on scholarship in identity studies and deception, this work examines the behavioral practices on Reddit that prompt users to question the authenticity of accounts, and how social signals of deception vary across distinct communities on the same platform. The study addresses three questions: (1) What behavioral practices on Reddit trigger suspicions of inauthenticity by other users? (2) How do user-defined characteristics of inauthentic accounts align with platform suspension outcomes of accounts deemed suspicious? (3) How do these practices differ across subreddits?

We argue that users leverage socio-cultural domain expertise to make judgements about the authenticity of identity performance on Reddit. Furthermore, we find that the social signals Redditors employ for evaluative evidence are not limited to traditional markers of identity like self-presentation (\hyperlink{ref:28}{Goffman, 1959}; \hyperlink{ref:42}{Marwick, 2013}), but extends to the content users share and the ways they engage with the platform itself. These methods of evaluation were made possible by now-defunct policies on site-wide transparency. Users draw on socio-cultural domain expertise at both the platform and community level to gauge authenticity, and the two are closely connected. What counts as accepted content or expected engagement varies across subreddits and produces diverse perspectives for identity performance in different communities. However, users do share some platform-wide expectations for identity performance. For example, an account that only shares posts and never comments or responds to other users violates expectations for behavior across different communities.

We also find notable gaps between user perceptions of inauthentic behavior and platform suspension outcomes of accounts deemed suspicious. Repurposing Reddit's transparency around account history, users have created informal mechanisms for trust and safety by publicly flagging potentially harmful accounts that formal suspension processes may not cover. Furthermore, Reddit's 2025 rule change allows users to hide their post and comment history, raising critical questions about the future of such informal policing structures and of user trust and safety more broadly. Hiding account history removes the very context users rely on to determine what qualifies as authentic behavior. Losing access to this context limits the autonomy of users and communities to determine who belongs and who does not, leaving those decisions in the hands of the platform almost entirely.

The extent of the misalignment between user suspicion and platform action becomes visible when comparing suspension outcomes across communities. On average, only about half of the accounts called out by users were suspended at the time of observation, with suspension rates varying across subreddits. Differences in distribution of active and suspended accounts may represent variation in the social expectations and community rules across subreddits, or indicate a difference in user vigilance between communities. For instance, topical areas like r/politics which may have previously been the focus of disinformation campaigns on other platforms (\hyperlink{ref:16}{DiResta et al., 2018}; \hyperlink{ref:33}{Hurtado et al., 2019}; \hyperlink{ref:38}{Lukito, 2020}) may be primed for suspicion and anticipate being targeted by deceptive accounts making users more aware of violations in expected identity performance.

It is important to note that we cannot know for certain that an account is inauthentic; suspension is one of the few, though not guaranteed, ways to validate community intuition about user identity. Though the ability to self-police offers clear advantages to communities in terms of agency and self-defining community identity, the same affordances are also at risk for abuse and weaponization. In some cases accounts deemed suspect may belong to legitimate users who were deliberately posted as a form of sanctioning by others who feel they should not be in the community, regardless of any deceptive behavior. Such behavior could harm individuals seeking to legitimately join a community but who struggle with understanding and implementing expected performance or isolate individuals that question group norms and actions. Even so, the fact that these accounts are perceived as problematic points to meaningful signal failures in identity performance, or disapproval within the community.

What counts as signal failure, however, and how those failures are recognized, is variable. Our analysis reveals user perceptions of inauthenticity on Reddit are not identified through an overarching fixed set of behaviors across the platform. Instead, they are a contextually embedded interpretation of user practices which are composed of various dynamic social signals. Importantly, no single signal is universally associated with perceived inauthenticity across subreddits, rather, users rely on combinations of signals (or lack thereof) interpreted through performative expectations grounded in the local subreddit culture. Because the role and impact of these signals are not generalizable across subreddits, developing platform-wide algorithmic moderation systems for identifying inauthentic accounts remains a significant challenge. Even within a single subreddit, accounts deemed suspicious do not behave the same way. Our study instead finds there are many different within-community archetypes of inauthentic accounts, suggesting that users are able to recognize nuanced elements of signal failure in their community across performative differences. These findings further highlight subreddits as unique spaces, housing a diversity of within-community expectations for how authentic membership should be performed and interpreted.

Shaped by norms and expectations for identity performance internal to each subreddit, Reddit's anonymity and community-based structure facilitate a distinctive discursive approach to informal moderation. Social signaling patterns that raise suspicion differ within and across subreddits, making it difficult for platform-wide, deterministic algorithms to account for performative failures at the community level. Leveraging platform transparency and socio-cultural domain expertise, users have found an alternative method of policing inauthentic accounts and contributing to community trust and safety on Reddit. These findings underscore both the importance and challenges of designing platform moderation tools that account for socio-cultural variance in the way authenticity is defined and performed.

By analyzing the social signals that generate user suspicion and the contextual evaluation of identity performance on Reddit, this study sheds light on how users engage in forms of moderation grounded in socio-cultural domain expertise. More broadly, this work suggests that transparency can empower users to create mechanisms of safety that platform moderation systems do not necessarily provide. However, these same affordances make communities vulnerable to weaponization, including the sanctioning or doxxing of legitimate users, though it is unclear how often this happens. As AI-controlled accounts become more accessible and more closely aligned with human behavior, understanding the types of information users leverage, and how they contextualize it, when evaluating wide-ranging displays of identity performance is crucial. This work provides a necessary foundation for adapting these mechanisms to identify accounts that may otherwise be overlooked at the platform level.

\section{Limitations and Ethical Considerations}\label{sec:6}

The findings of this study should be interpreted with an understanding of its limitations. The authenticity of active accounts cannot be determined with certainty; they may be inauthentic reflecting different behavioral indicators than their suspended counterparts, or they may be legitimate users. Furthermore, users posting in r/TheseFuckingAccounts are primed for suspicion as the subreddit encourages surfacing and reporting suspicious accounts. As a result, conclusions about inauthentic characteristics may not translate to the general user population of the subreddits in which the suspicious accounts appeared. Additionally, this research is limited to English-language communities due to linguistic familiarity for the research team. Furthermore, posts collected in this research appeared on Reddit before December 31, 2022 when Large Language Models (LLMs) with access to the internet were not yet in widespread use. It remains unclear how LLMs may affect users' ability to make determinations about authenticity, or which characteristics invite suspicion in those cases. Finally, not all intentionally deceptive acts are malicious. Safety, privacy, and self-perception can also motivate deceptive behaviors (\hyperlink{ref:28}{Goffman, 1959}; \hyperlink{ref:30}{Guo et al., 2021}), an important ethical consideration for any attempt to identify deceptive individuals or acts (\hyperlink{ref:57}{Proferes et al., 2021}).

\section{Conclusion}\label{sec:7}

This study suggests user-defined perceptions of inauthenticity in online communities and automated detection mechanisms may be substantially misaligned. Deeply contextual, users' assertions of inauthenticity on Reddit are embedded in the performative norms and expectations of their respective communities. Yet, platform-level moderation strategies and tools constrain how those judgements can be translated into action (\hyperlink{ref:25}{Gillespie, 2019}). As a result, accounts that exhibit performative inconsistencies to community members but do not clearly violate platform rules, may remain active indefinitely, creating opportunities for malicious actors to embed themselves in these communities. Spaces like r/TheseFuckingAccounts offer a novel method of bridging this gap. Functioning as informal moderation structures, they surface contextually grounded evidence that formal systems may overlook, enabling users to collectively police the boundaries of community identity. These findings suggest platform affordances and governance policies should empower communities to take a more active role in defining and enforcing authentic behavior, not only by providing space to convene, but by preserving informational frameworks such as profile transparency that make informal moderation possible.

\section*{Acknowledgements}
This work was supported by the University of Washington's Center for an Informed Public. We thank Saloni Dash, Sydney DeMets, Kayla Duskin, Alexandros Efstratiou, Kristen Engel, Maddy Jalbert, Joanna J.E. Mendy, and Rachel Moran for their thoughtful comments and feedback on earlier drafts of this manuscript.

\FloatBarrier
\section*{References}
\begingroup
\small\setlength{\parskip}{0.35em}\setlength{\leftskip}{2em}\setlength{\parindent}{-2em}\raggedright
\hypertarget{ref:0}{}Addawood, A., Badawy, A., Lerman, K., \& Ferrara, E. (2019). Linguistic Cues to Deception: Identifying Political Trolls on Social Media. Proceedings of the International AAAI Conference on Web and Social Media, 13, 15--25. \url{https://doi.org/10.1609/icwsm.v13i01.3205}

\hypertarget{ref:1}{}Anthropic (2026, September 10). Detecting and countering misuse of AI: September 2026 {[}Report{]}.

\hypertarget{ref:2}{}Arif, A., Stewart, L. G., \& Starbird, K. (2018). Acting the Part: Examining Information Operations Within \#BlackLivesMatter Discourse. Proceedings of the ACM on Human-Computer Interaction, 2(CSCW), 1--27. \url{https://doi.org/10.1145/3274289}

\hypertarget{ref:3}{}Banet-Weiser, S. (2021). Gender, Social Media, and the Labor of Authenticity. American Quarterly, 73(1), 141--144. \url{https://doi.org/10.1353/aq.2021.0008}

\hypertarget{ref:4}{}Bastos, M., \& Farkas, J. (2019). ``Donald Trump Is My President!'': The Internet Research Agency Propaganda Machine. Social Media + Society, 5(3), 2056305119865466. \url{https://doi.org/10.1177/2056305119865466}

\hypertarget{ref:5}{}Buller, D. B., \& Burgoon, J. K. (1996). Interpersonal Deception Theory. Communication Theory, 6(3), 203--242. \url{https://doi.org/10.1111/j.1468-2885.1996.tb00127.x}

\hypertarget{ref:6}{}Burgoon, J., \& Hubbard, A. S. E. (2005). Cross-cultural and intercultural applications of expectancy violations theory and interaction adaptation theory. Theorizing about Intercultural Communication, 149--171.

\hypertarget{ref:7}{}Brock, J. A. (2020). Distributed Blackness. In Distributed Blackness. New York University Press. \url{https://www.degruyter.com/document/doi/10.18574/9781479811908/html}

\hypertarget{ref:8}{}Campello, R. J. G. B., Moulavi, D., \& Sander, J. (2013). Density-Based Clustering Based on Hierarchical Density Estimates. In J. Pei, V. S. Tseng, L. Cao, H. Motoda, \& G. Xu (Eds.), Advances in Knowledge Discovery and Data Mining (pp. 160--172). Springer. \url{https://doi.org/10.1007/978-3-642-37456-2_14}

\hypertarget{ref:9}{}Chavoshi, N., \& Mueen, A. (2018). Model Bots, not Humans on Social Media. 2018 IEEE/ACM International Conference on Advances in Social Networks Analysis and Mining (ASONAM), 178--185. \url{https://doi.org/10.1109/ASONAM.2018.8508279}

\hypertarget{ref:10}{}Chen, T., \& Guestrin, C. (2016). XGBoost: A Scalable Tree Boosting System. Proceedings of the 22nd ACM SIGKDD International Conference on Knowledge Discovery and Data Mining, 785--794. \url{https://doi.org/10.1145/2939672.2939785}

\hypertarget{ref:11}{}Crabtree, C., Kim, J. Y., Gaddis, S. M., Holbein, J. B., Guage, C., \& Marx, W. W. (2023). Validated names for experimental studies on race and ethnicity. Scientific Data, 10(1), 130. \url{https://doi.org/10.1038/s41597-023-01947-0}

\hypertarget{ref:12}{}Crawford, K., \& Gillespie, T. (2016). What is a flag for? Social media reporting tools and the vocabulary of complaint. New Media \& Society, 18(3), 410--428. \url{https://doi.org/10.1177/1461444814543163}

\hypertarget{ref:13}{}Cross, C., \& Layt, R. (2022). ``I Suspect That the Pictures Are Stolen'': Romance Fraud, Identity Crime, and Responding to Suspicions of Inauthentic Identities. Social Science Computer Review, 40(4), 955--973. \url{https://doi.org/10.1177/0894439321999311}

\hypertarget{ref:14}{}Dash, S., Xu, Y., Jalbert, M., \& Spiro, E. S. (2025). The persuasive potential of AI-paraphrased information at scale. PNAS Nexus, 4(7), pgaf207. \url{https://doi.org/10.1093/pnasnexus/pgaf207}

\hypertarget{ref:15}{}DiResta, R., Grossman, S., K.H, \& Miller, C. (2019). \emph{Analysis of Twitter Takedown of State-Backed Operation Attributed to Saudi Arabian Digital Marketing Firm Smaat `(TAKEDOWN)}. \url{https://fsi.stanford.edu/publication/twitter-takedown-saudi-smaat}

\hypertarget{ref:16}{}DiResta, R., Shaffer, K., Ruppel, B., Sullivan, D., \& Matney, R. (2018). The Tactics \& Tropes of the Internet Research Agency. 103

\hypertarget{ref:17}{}Donath, J. S. (1999). Identity and deception in the virtual community. In M. A. Smith \& P. Kollock (Eds.), Communities in cyberspace. Routledge. \url{https://doi.org/10.4324/9780203194959-11}

\hypertarget{ref:18}{}Donath, J. (2007). Signals in Social Supernets. Journal of Computer-Mediated Communication, 13(1), 231--251. \url{https://doi.org/10.1111/j.1083-6101.2007.00394.x}

\hypertarget{ref:19}{}Dynel, M., \& Ross, A. S. (2021). You Don't Fool Me: On Scams, Scambaiting, Deception, and Epistemological Ambiguity at R/scambait on Reddit. Social Media + Society, 7(3), 20563051211035698. \url{https://doi.org/10.1177/20563051211035698}

\hypertarget{ref:20}{}Engstrom, E., \& Feamster, N. (2017). The limits of filtering: A look at the functionality \& shortcomings of content detection tools. Engine. \url{https://www.engine.is/the-limits-of-filtering}

\hypertarget{ref:21}{}Ferrara, E., Varol, O., Davis, C., Menczer, F., \& Flammini, A. (2016). The rise of social bots. Communications of the ACM, 59(7), 96--104. \url{https://doi.org/10.1145/2818717}

\hypertarget{ref:22}{}Florini, S. (2014). Tweets, Tweeps, and Signifyin': Communication and Cultural Performance on ``Black Twitter.'' \emph{Television \& New Media}, \emph{15}(3), 223--237. \url{https://doi.org/10.1177/1527476413480247}

\hypertarget{ref:23}{}Freelon, D., Bossetta, M., Wells, C., Lukito, J., Xia, Y., \& Adams, K. (2020). Black Trolls Matter: Racial and Ideological Asymmetries in Social Media Disinformation. Social Science Computer Review, 0894439320914853. \url{https://doi.org/10.1177/0894439320914853}

\hypertarget{ref:24}{}Gibson, A. (2019). Free Speech and Safe Spaces: How Moderation Policies Shape Online Discussion Spaces. Social Media + Society, 5(1), 2056305119832588. \url{https://doi.org/10.1177/2056305119832588}

\hypertarget{ref:25}{}Gillespie, T. (2019). Custodians of the Internet: Platforms, Content Moderation, and the Hidden Decisions That Shape Social Media. Yale University Press. \url{https://doi.org/10.12987/9780300235029}

\hypertarget{ref:26}{}Glaser, B. G., \& Strauss, A. L. (1967). The discovery of grounded theory: Strategies for qualitative research. Aldine Publishing Company.

\hypertarget{ref:27}{}Goel, V., Raj, S., \& Ravichandran, P. (2018, July 18). How WhatsApp Leads Mobs to Murder in India. The New York Times. \url{https://www.nytimes.com/interactive/2018/07/18/technology/whatsapp-india-killings.html}

\hypertarget{ref:28}{}Goffman, E. (1959). \emph{The presentation of self in everyday life}. Bantam Doubleday Dell Publishing Group

\hypertarget{ref:29}{}Goldstein, J. A., Sastry, G., Musser, M., DiResta, R., Gentzel, M., \& Sedova, K. (2023). Generative Language Models and Automated Influence Operations: Emerging Threats and Potential Mitigations. \url{https://doi.org/10.48550/arXiv.2301.04246}

\hypertarget{ref:30}{}Guo, Z., Cho, J.-H., Chen, I.-R., Sengupta, S., Hong, M., \& Mitra, T. (2021). Online Social Deception and Its Countermeasures: A Survey. IEEE Access, 9, 1770--1806. IEEE Access. \url{https://doi.org/10.1109/ACCESS.2020.3047337}

\hypertarget{ref:31}{}Hampton, R. (2019, April 23). The Black Feminists Who Saw the Alt-Right Threat Coming. Slate. \url{https://slate.com/technology/2019/04/black-feminists-alt-right-twitter-gamergate.html}

\hypertarget{ref:32}{}Haythornthwaite, C. (2023). Moderation, Networks, and Anti-Social Behavior Online. Social Media + Society, 9(3), 20563051231196874. \url{https://doi.org/10.1177/20563051231196874}

\hypertarget{ref:33}{}Hurtado, S., Ray, P., \& Marculescu, R. (2019). Bot Detection in Reddit Political Discussion. Proceedings of the Fourth International Workshop on Social Sensing, SocialSense'19, 30--35. \url{https://doi.org/10.1145/3313294.3313386}

\hypertarget{ref:34}{}Keller, F., Schoch, D., Stier, S., \& Yang, J. (2017). How to Manipulate Social Media: Analyzing Political Astroturfing Using Ground Truth Data from South Korea. Proceedings of the International AAAI Conference on Web and Social Media, 11(1), 564--567. \url{https://doi.org/10.1609/icwsm.v11i1.14941}

\hypertarget{ref:35}{}LaCapria, K. (2016, November 15). Pepsi CEO Tells Trump Supporters to Take Their Business Elsewhere. Snopes. \url{https://www.snopes.com//fact-check/pepsi-ceo-tells-trump-supporters-to-take-their-business-elsewhere/}

\hypertarget{ref:36}{}Lareki, A., Altuna, J., \& Martínez-de-Morentin, J.-I. (2023). Fake digital identity and cyberbullying. Media, Culture \& Society, 45(2), 338--353. \url{https://doi.org/10.1177/01634437221126081}

\hypertarget{ref:37}{}Loomba, S., de Figueiredo, A., Piatek, S. J., de Graaf, K., \& Larson, H. J. (2021). Measuring the impact of COVID-19 vaccine misinformation on vaccination intent in the UK and USA. Nature Human Behaviour, 5(3), 407--407. \url{https://doi.org/10.1038/s41562-021-01088-7}

\hypertarget{ref:38}{}Lukito, J. (2020). Coordinating a Multi-Platform Disinformation Campaign: Internet Research Agency Activity on Three U.S. Social Media Platforms, 2015 to 2017. Political Communication, 37(2), 238--255. \url{https://doi.org/10.1080/10584609.2019.1661889}

\hypertarget{ref:39}{}Lundberg, S. M., Erion, G., Chen, H., DeGrave, A., Prutkin, J. M., Nair, B., Katz, R., Himmelfarb, J., Bansal, N., \& Lee, S.-I. (2020). From local explanations to global understanding with explainable AI for trees. Nature Machine Intelligence, 2(1), 56--67. \url{https://doi.org/10.1038/s42256-019-0138-9}

\hypertarget{ref:40}{}Lundberg, S. M., \& Lee, S.-I. (2017). A Unified Approach to Interpreting Model Predictions. Advances in Neural Information Processing Systems, 30. \href{https://papers.nips.cc/paper_files/paper/2017/hash/8a20a8621978632d76c43dfd28b67767-Abstract.html}{https://papers.nips.cc/paper\_files/paper/2017/hash/8a20a8621978632d76c43dfd28b67767-Abstract.html}

\hypertarget{ref:41}{}Matias, J. N. (2019). The Civic Labor of Volunteer Moderators Online. Social Media + Society, 5(2), 2056305119836778. \url{https://doi.org/10.1177/2056305119836778}

\hypertarget{ref:42}{}Marwick, A. E. (2013). Online Identity. In \emph{A Companion to New Media Dynamics} (pp. 355--364). John Wiley \& Sons, Ltd. \url{https://doi.org/10.1002/9781118321607.ch23}

\hypertarget{ref:43}{}Marwick, A. E., \& boyd, d. (2011). I tweet honestly, I tweet passionately: Twitter users, context collapse, and the imagined audience. New Media \& Society, 13(1), 114--133. \url{https://doi.org/10.1177/1461444810365313}

\hypertarget{ref:44}{}McInnes, L., Healy, J., \& Astels, S. (2017). hdbscan: Hierarchical density based clustering. The Journal of Open Source Software, 2(11), 205. \url{https://doi.org/10.21105/joss.00205}

\hypertarget{ref:45}{}McInnes, L., Healy, J., \& Melville, J. (2018a, February 9). UMAP: Uniform Manifold Approximation and Projection for Dimension Reduction. arXiv.Org. \url{https://arxiv.org/abs/1802.03426v3}

\hypertarget{ref:46}{}McInnes, L., Healy, J., Saul, N., \& Großberger, L. (2018b). UMAP: Uniform Manifold Approximation and Projection. Journal of Open Source Software, 3(29), 861. \url{https://doi.org/10.21105/joss.00861}

\hypertarget{ref:47}{}Mei, Q., Xie, Y., Yuan, W., \& Jackson, M. O. (2024). A Turing test of whether AI chatbots are behaviorally similar to humans. Proceedings of the National Academy of Sciences, 121(9), e2313925121. \url{https://doi.org/10.1073/pnas.2313925121}

\hypertarget{ref:48}{}Moser, C., Resnick, P., \& Schoenebeck, S. (2017). Community Commerce: Facilitating Trust in Mom-to-Mom Sale Groups on Facebook. Proceedings of the 2017 CHI Conference on Human Factors in Computing Systems, CHI '17, 4344--4357. \url{https://doi.org/10.1145/3025453.3025550}

\hypertarget{ref:49}{}Mueller, R. S. (2019). Report on the Investigation into Russian Interference in the 2016 Presidential Election.

\hypertarget{ref:50}{}Neill Hoch, I. (2020). Russian Internet Research Agency Disinformation Activities on Tumblr: Identity, Privacy, and Ambivalence. Social Media + Society, 6(4), 2056305120961783. \url{https://doi.org/10.1177/2056305120961783}

\hypertarget{ref:51}{}Ong, J. C., \& Cabañes, J. V. A. (2018)\emph{.} Architects of Networked Disinformation: Behind the Scenes of Troll Accounts and Fake News Production in the Philippines. \emph{University of Massachusetts Amherst}. \url{https://doi.org/10.7275/2CQ4-5396}

\hypertarget{ref:52}{}Papacharissi, Z. (Ed.). (2011). \emph{A networked self: Identity, community, and culture on social network sites}. Routledge. \url{https://doi.org/10.4324/9780203876527}

\hypertarget{ref:53}{}Peterson, R. A. (2005). In Search of Authenticity. \url{https://doi.org/10.1111/j.1467-6486.2005.00533.x}

\hypertarget{ref:54}{}Phadke, S., \& Mitra, T. (2020). Many Faced Hate: A Cross Platform Study of Content Framing and Information Sharing by Online Hate Groups. In Proceedings of the 2020 CHI Conference on Human Factors in Computing Systems (pp. 1--13). Association for Computing Machinery. \url{https://doi.org/10.1145/3313831.3376456}

\hypertarget{ref:55}{}Pinch, A., Fiers, F., Birnholtz, J., Fisher, J., \& Reilly, B. (2025). ``Is it time for me to be authentic?'': Understanding, performing, and evaluating authenticity on BeReal. \emph{New Media \& Society}, \emph{27}(11), 6315-6333. \url{https://doi.org/10.1177/14614448241267731}

\hypertarget{ref:56}{}Pozzana, I., \& Ferrara, E. (2020). Measuring Bot and Human Behavioral Dynamics. Frontiers in Physics, 8, 125. \url{https://doi.org/10.3389/fphy.2020.00125}

\hypertarget{ref:57}{}Proferes, N., Jones, N., Gilbert, S., Fiesler, C., \& Zimmer, M. (2021). Studying Reddit: A Systematic Overview of Disciplines, Approaches, Methods, and Ethics. Social Media + Society, 7(2), 20563051211019004. \url{https://doi.org/10.1177/20563051211019004}

\hypertarget{ref:58}{}Saeed, M. H., Ali, S., Blackburn, J., Cristofaro, E. D., Zannettou, S., \& Stringhini, G. (2022). TrollMagnifier: Detecting State-Sponsored Troll Accounts on Reddit. 2022 IEEE Symposium on Security and Privacy (SP), 2161--2175. \url{https://doi.org/10.1109/SP46214.2022.9833706}

\hypertarget{ref:59}{}Sim, J., \& Wright, C. C. (2005). The Kappa Statistic in Reliability Studies: Use, Interpretation, and Sample Size Requirements. Physical Therapy, 85(3), 257--268. \url{https://doi.org/10.1093/ptj/85.3.257}

\hypertarget{ref:60}{}Smaldino, P. E., Flamson, T. J., \& McElreath, R. (2018). The Evolution of Covert Signaling. \emph{Scientific Reports}, \emph{8}(1), 4905. \url{https://doi.org/10.1038/s41598-018-22926-1}

\hypertarget{ref:61}{}Subrahmanian, V. S., Burgoon, J. K., \& Dunbar, N. E. (2021). Detecting Trust and Deception in Group Interaction. Springer Nature. \url{https://doi.org/10.1007/978-3-030-54383-9}

\hypertarget{ref:62}{}Reddit. (2024). Transparency report: July to December 2024. Retrieved August 29, 2025, from \url{https://redditinc.com/policies/transparency-report-july-to-december-2024}

\hypertarget{ref:63}{}Reddit. (2025a). Reddit rules. Retrieved August 21, 2025, from \url{https://redditinc.com/policies/reddit-rules}

\hypertarget{ref:64}{}Reddit. (2025b, June 3). Curate your Reddit profile content with new controls {[}Online forum post{]}. Reddit. \url{https://www.reddit.com/r/reddit/comments/1l2hl4l/curate_your_reddit_profile_content_with_new/}

\hypertarget{ref:65}{}Reddit. (2026, May 19). Spam. Reddit Help. Retrieved September 24, 2026, from \url{https://support.reddithelp.com/hc/en-us/articles/360043504051-Spam}

\hypertarget{ref:66}{}r/politics. (n.d.). Rules: Community guidelines. Reddit. Retrieved November 30, 2026, from \url{https://www.reddit.com/r/politics/wiki/index/}

\hypertarget{ref:67}{}Rid, T. (2020). Active Measures: The Secret History of Disinformation and Political Warfare. Farrar, Straus and Giroux.

\hypertarget{ref:68}{}Starbird, K., DiResta, R., \& DeButts, M. (2023). Influence and Improvisation: Participatory Disinformation during the 2020 US Election. Social Media + Society, 9(2), 20563051231177943. \url{https://doi.org/10.1177/20563051231177943}

\hypertarget{ref:69}{}stuck\_in\_the\_matrix, Watchful1, RaiderBDev. (2025).Reddit comments/submissions 2005-06 to 2025-06. \emph{Academic Torrents}. \url{https://academictorrents.com/}

\hypertarget{ref:70}{}Tajfel, H. (1982). Social Psychology of Intergroup Relations. \emph{Annual Review of Psychology}, \emph{33}(1), 1--39. \url{https://doi.org/10.1146/annurev.ps.33.020182.000245}

\hypertarget{ref:71}{}Van Der Walt, E., \& Eloff, J. (2018). Using Machine Learning to Detect Fake Identities: Bots vs Humans. IEEE Access, 6, 6540--6549. \url{https://doi.org/10.1109/ACCESS.2018.2796018}

\hypertarget{ref:72}{}Vishnuprasad, P. S., Nogara, G., Cardoso, F., Cresci, S., Giordano, S., \& Luceri, L. (2024). Tracking Fringe and Coordinated Activity on Twitter Leading Up to the US Capitol Attack. Proceedings of the International AAAI Conference on Web and Social Media, 18, 1557--1570. \url{https://doi.org/10.1609/icwsm.v18i1.31409}

\hypertarget{ref:73}{}Xia, Y., Lukito, J., Zhang, Y., Wells, C., Kim, S. J., \& Tong, C. (2019). Disinformation, performed: Self-presentation of a Russian IRA account on Twitter. Information, Communication \& Society, 22(11), 1646--1664. \url{https://doi.org/10.1080/1369118X.2019.1621921}

\hypertarget{ref:74}{}Yang, K.-C., \& Menczer, F. (2024). Anatomy of an AI-powered malicious social botnet. Journal of Quantitative Description: Digital Media, 4. \url{https://doi.org/10.51685/jqd.2024.icwsm.7}

\hypertarget{ref:75}{}Zannettou, S., Caulfield, T., Setzer, W., Sirivianos, M., Stringhini, G., \& Blackburn, J. (2019). Who Let The Trolls Out?: Towards Understanding State-Sponsored Trolls. Proceedings of the 10th ACM Conference on Web Science, 353--362. \url{https://doi.org/10.1145/3292522.3326016}

\hypertarget{ref:76}{}Zhang, J., Hamilton, W., Danescu-Niculescu-Mizil, C., Jurafsky, D., \& Leskovec, J. (2017). Community Identity and User Engagement in a Multi-Community Landscape. Proceedings of the International AAAI Conference on Web and Social Media, 11(1), Article 1. \url{https://doi.org/10.1609/icwsm.v11i1.14904}

\endgroup

\clearpage
\FloatBarrier
\section*{Appendix A. Codebook for Classifying Suspicious Behaviors}\phantomsection\label{app:A}

Table A.1 lists the qualitative coding schema and associated definitions.

{\small\renewcommand{\arraystretch}{1.25}\setlength{\tabcolsep}{5pt}
\begin{longtable}{|>{\raggedright\arraybackslash}p{\dimexpr 0.260\linewidth-2\tabcolsep-1.25\arrayrulewidth\relax}|>{\raggedright\arraybackslash}p{\dimexpr 0.260\linewidth-2\tabcolsep-1.25\arrayrulewidth\relax}|>{\raggedright\arraybackslash}p{\dimexpr 0.480\linewidth-2\tabcolsep-1.25\arrayrulewidth\relax}|}
\multicolumn{3}{@{}l@{}}{\phantomsection\label{tab:A.1}\textbf{Table A.1.}}\\[1pt]
\hline
\textbf{Code} & \textbf{Sub-codes} & \textbf{Description} \\
\hline
\endfirsthead
\hline
\textbf{Code} & \textbf{Sub-codes} & \textbf{Description} \\
\hline
\endhead
\hline
\endfoot
Suspected account outcome & Still Active & User is not deleted/suspended and is otherwise capable of interacting with the platform at time of analysis \\
\cline{2-3}
 & Deleted & User removed account \\
\cline{2-3}
 & Suspended & Platform removed account \\
\hline
Location flagged \newline (Where did users see inauthentic behavior?) & Posts & Posts were source of concern \\
\cline{2-3}
 & Comments & Comments were source of concern \\
\cline{2-3}
 & Account & Account level details (such as creation date or user name) were source of concern \\
\cline{2-3}
 & N/A & Not mentioned or otherwise not applicable \\
\hline
What user practices were flagged? & Content Practices & Behaviors related to the selection or use of post/comment content \\
\cline{2-3}
 & Platform Engagement Practices & Behaviors related to interaction with Reddit at the platform level \\
\cline{2-3}
 & Self-presentation Practices & Behaviors related to an account's social interaction and representation of identity \\
\hline
\multicolumn{3}{|l|}{\textbf{Content Practices}} \\
\hline
Content alignment & * & Content of post/comment does not fit the theme of the subreddit or discussion in which it appears \\
\hline
Drastic change in type of content shared & * & User changes subject or style of content shared abruptly \\
\hline
Content Structure & Text & Content is purely textual \\
\cline{2-3}
 & URL Links & Content contains links to websites outside of Reddit \\
\cline{2-3}
 & Visual media & Content contains images/videos/GIFs \\
\cline{2-3}
 & N/A & Not mentioned \\
\hline
Copying/Pasting Content & From Reddit & Content is copied and pasted from other posts/comments on Reddit \\
\cline{2-3}
 & From external site & Content is copied and pasted from an external site such as a news article, YouTube comments, blog sites, Quora, etc. \\
\hline
What type of content is shared? & Blog sites and YouTube channels & N/A \\
\cline{2-3}
 & Crypto & N/A \\
\cline{2-3}
 & Politics & Political extremism as defined by user \\
\cline{2-3}
 & Pornography & N/A \\
\cline{2-3}
 & Sale of items & N/A \\
\cline{2-3}
 & Other & N/A \\
\cline{2-3}
 & N/A & N/A \\
\hline
Other & * & Any content practices not specifically outlined by the codebook \\
\hline
\multicolumn{3}{|l|}{\textbf{Platform Engagement Practices}} \\
\hline
Deceptive Editing & * & Adding or removing anything from a post/comment or altering it in any way once it has been posted \\
\hline
Coordinated behavior & * & Repeatedly interacting with at least one other suspicious account on multiple posts or comments \\
\hline
Excessive crossposting & * & Using the Reddit crossposting function to share the same post to multiple subreddits simultaneously \\
\hline
Interactive frequency and mode of interaction & * & How often the account engages with the platform with posts/comments \\
\hline
Age of account & * & How old the suspicious account is \\
\hline
Karma level & * & The point-based measure of social clout an account has earned on Reddit \\
\hline
Other & * & Any platform engagement practices not specifically outlined by the codebook \\
\hline
\multicolumn{3}{|l|}{\textbf{Self-presentation Practices}} \\
\hline
Language use & * & Inappropriate use of  grammar, phrasing, or community terminology in context \\
\hline
Naming conventions & * & Username of the account \\
\hline
Knowledge of community norms and expectations & * & Knowledge of behavior, values, rules, and customs of a subreddit \\
\hline
Inconsistent personal details & * & Information about age, gender, or descriptions of general life experiences are inconsistent across posts/comments \\
\hline
Provocative/instigating disagreement & * & Account engages in trolling behavior by provoking  other users or instigating disagreement \\
\hline
Other & * & Any self-presentation practices not specifically outlined by the codebook \\
\end{longtable}}

\emph{* No additional sub-codes used}

\FloatBarrier
\section*{Appendix B. Model Performance}\phantomsection\label{app:B}

Table B.1 reports model performance across four metrics (accuracy, precision, recall, and F1) for all samples. In general, the model achieves reasonably good accuracy and F1 scores indicating a discernible difference between the practices users observe in suspended and active accounts. However, there are some exceptions in the degree of difference observed as in BPT with a precision score of .67 and NC with an F1 of .69. While the overall performance of the model suggests active and suspended accounts are largely distinguishable, low precision scores for BPT and low recall scores for NC suggest some overlap in the behavior of active and suspended accounts within these samples. This overlap highlights the importance of understanding the complexity of the underlying data structure and how it might influence algorithmic outcomes.

\needspace{8\baselineskip}
{\small\renewcommand{\arraystretch}{1.25}\setlength{\tabcolsep}{5pt}
\noindent\begin{tabular}{|>{\raggedright\arraybackslash}p{\dimexpr 0.280\linewidth-2\tabcolsep-1.25\arrayrulewidth\relax}|>{\centering\arraybackslash}p{\dimexpr 0.180\linewidth-2\tabcolsep-1.25\arrayrulewidth\relax}|>{\centering\arraybackslash}p{\dimexpr 0.180\linewidth-2\tabcolsep-1.25\arrayrulewidth\relax}|>{\centering\arraybackslash}p{\dimexpr 0.180\linewidth-2\tabcolsep-1.25\arrayrulewidth\relax}|>{\centering\arraybackslash}p{\dimexpr 0.180\linewidth-2\tabcolsep-1.25\arrayrulewidth\relax}|}
\multicolumn{5}{@{}l@{}}{\phantomsection\label{tab:B.1}\textbf{Table B.1.} \emph{Model Performance (XGBOOST w/SHAP)}}\\[1pt]
\hline
\textbf{Sample Name} & \textbf{Accuracy} & \textbf{Precision} & \textbf{Recall} & \textbf{F1} \\
\hline
AR & .78 & .75 & .81 & .78 \\
\hline
BPT & .71 & .67 & .98 & .79 \\
\hline
MI & .82 & .76 & .98 & .86 \\
\hline
POL & .82 & .77 & .78 & .78 \\
\hline
NC & .81 & .87 & .57 & .69 \\
\hline
\end{tabular}}\par\vspace{6pt}

\FloatBarrier
\section*{Appendix C. Feature Impact on Account Outcome for Remaining Samples}\phantomsection\label{app:C}

The figures in Appendix C depict beeswarm plots of the four remaining samples (BPT, MI, POL, and NC) ranking features by their impact on the predicted probability that an account in each sample is active rather than suspended. Each dot represents a single account, with darker dots indicating the presence of a feature and lighter dots indicating absence. Only the top five features are shown for readability.

\begin{figure}[H]
\phantomsection\label{fig:C.1}
\raggedright\textbf{Figure C.1}\par\vspace{3pt}
\centering\includegraphics[width=\linewidth]{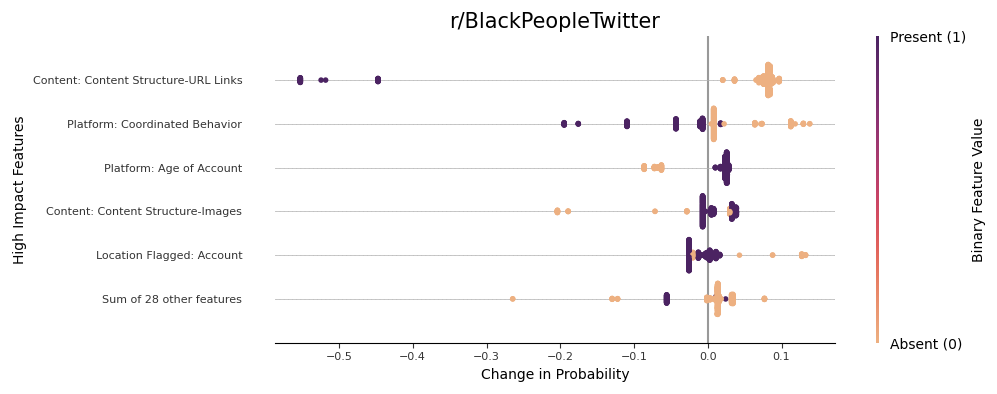}\par
\end{figure}

\begin{figure}[H]
\phantomsection\label{fig:C.2}
\raggedright\textbf{Figure C.2}\par\vspace{3pt}
\centering\includegraphics[width=\linewidth]{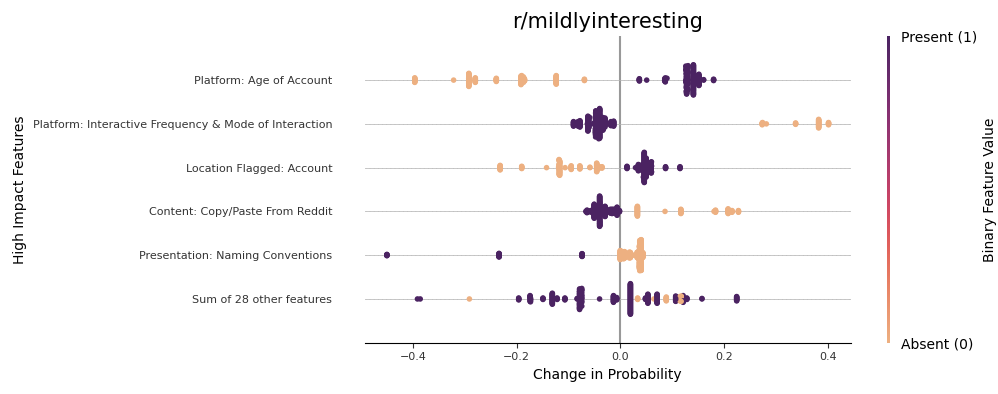}\par
\end{figure}

\begin{figure}[H]
\phantomsection\label{fig:C.3}
\raggedright\textbf{Figure C.3}\par\vspace{3pt}
\centering\includegraphics[width=\linewidth]{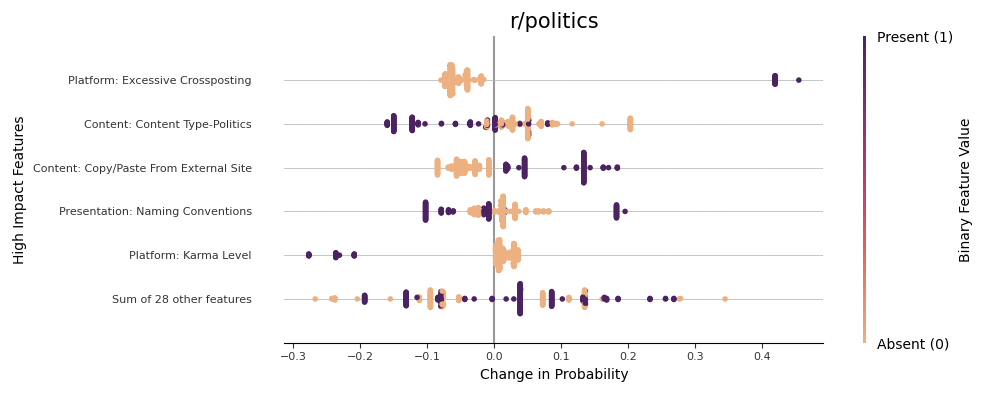}\par
\end{figure}

\begin{figure}[H]
\phantomsection\label{fig:C.4}
\raggedright\textbf{Figure C.4}\par\vspace{3pt}
\centering\includegraphics[width=\linewidth]{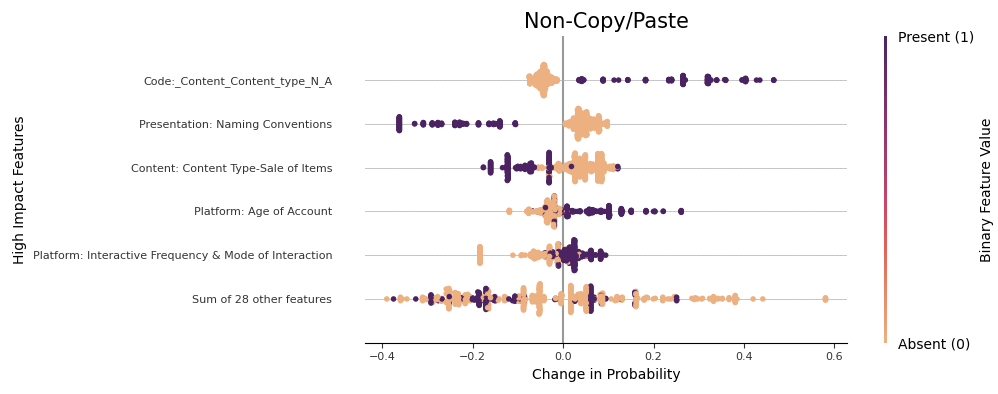}\par
\end{figure}

\FloatBarrier
\section*{Appendix D. Feature Impact and Frequency by Cluster for Remaining Samples}\phantomsection\label{app:D}

The figures in Appendix D compare the impact of individual features on cluster membership (top) with the frequency of each feature's occurrence (bottom) for the remaining four samples (BPT, MI, POL, and NC). Feature impact displays the percentage change in probability of an account belonging to a specific cluster based on individual features. The presence or absence of a feature in combination with other features can have as much or more impact on cluster membership than a single high-frequency feature. Although there are similarities in individual feature overlap among clusters, each cluster represents a distinct archetype of behavior within and across subreddits.

\begin{figure}[H]
\phantomsection\label{fig:D.1}
\raggedright\textbf{Figure D.1}\par\vspace{3pt}
\centering\includegraphics[width=0.8\linewidth]{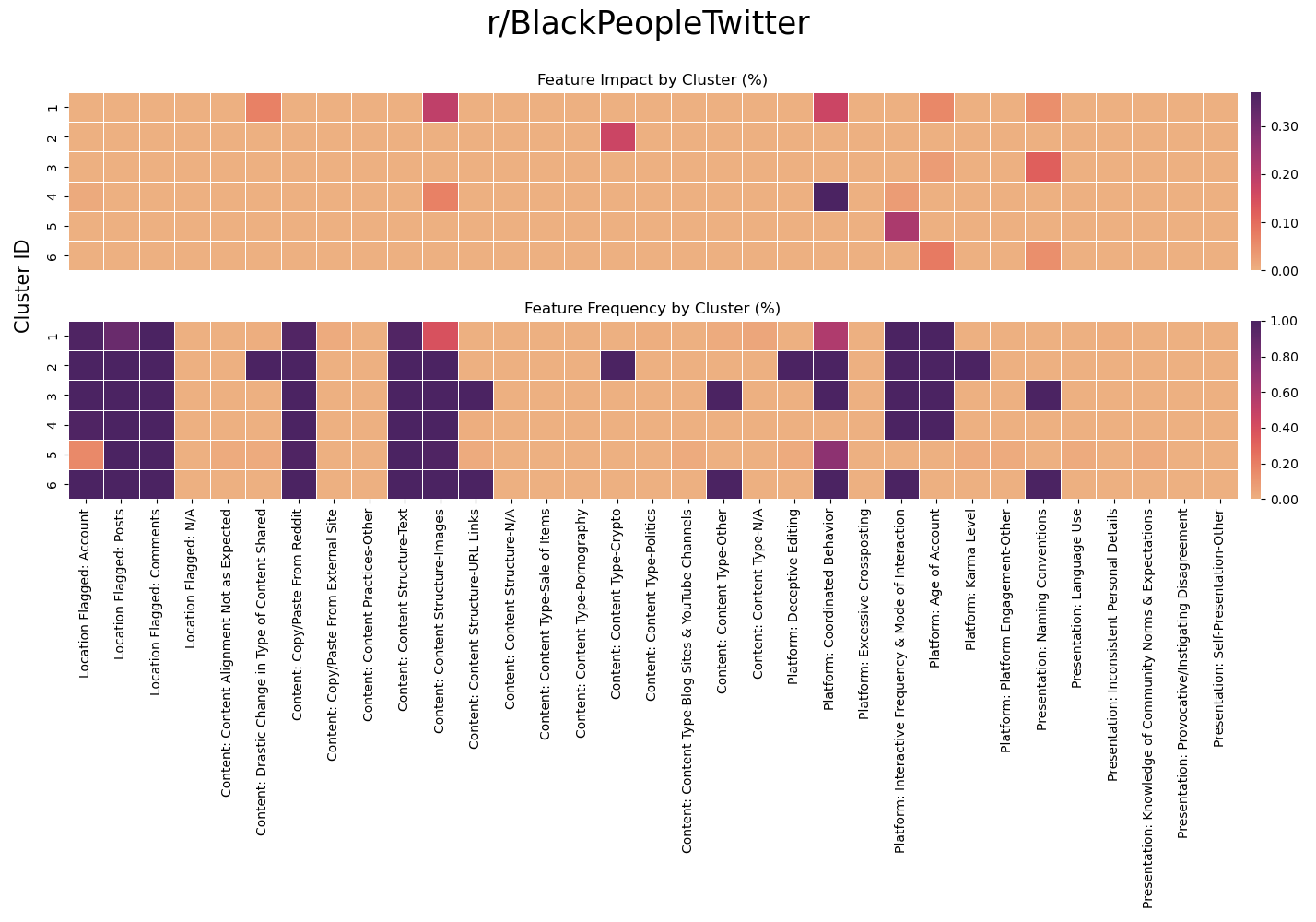}\par
\end{figure}

\begin{figure}[H]
\phantomsection\label{fig:D.2}
\raggedright\textbf{Figure D.2}\par\vspace{3pt}
\centering\includegraphics[width=0.8\linewidth]{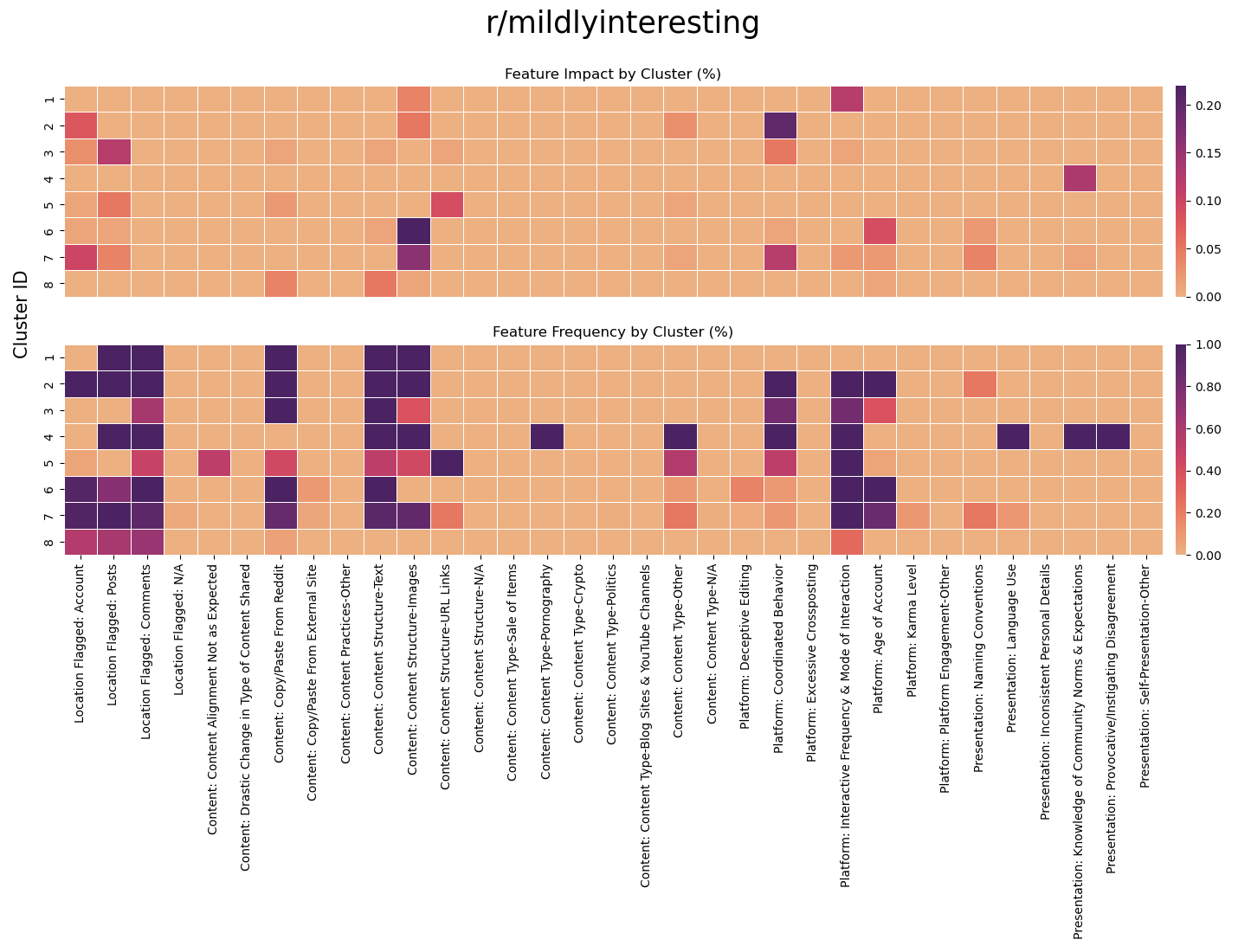}\par
\end{figure}

\begin{figure}[H]
\phantomsection\label{fig:D.3}
\raggedright\textbf{Figure D.3}\par\vspace{3pt}
\centering\includegraphics[width=0.8\linewidth]{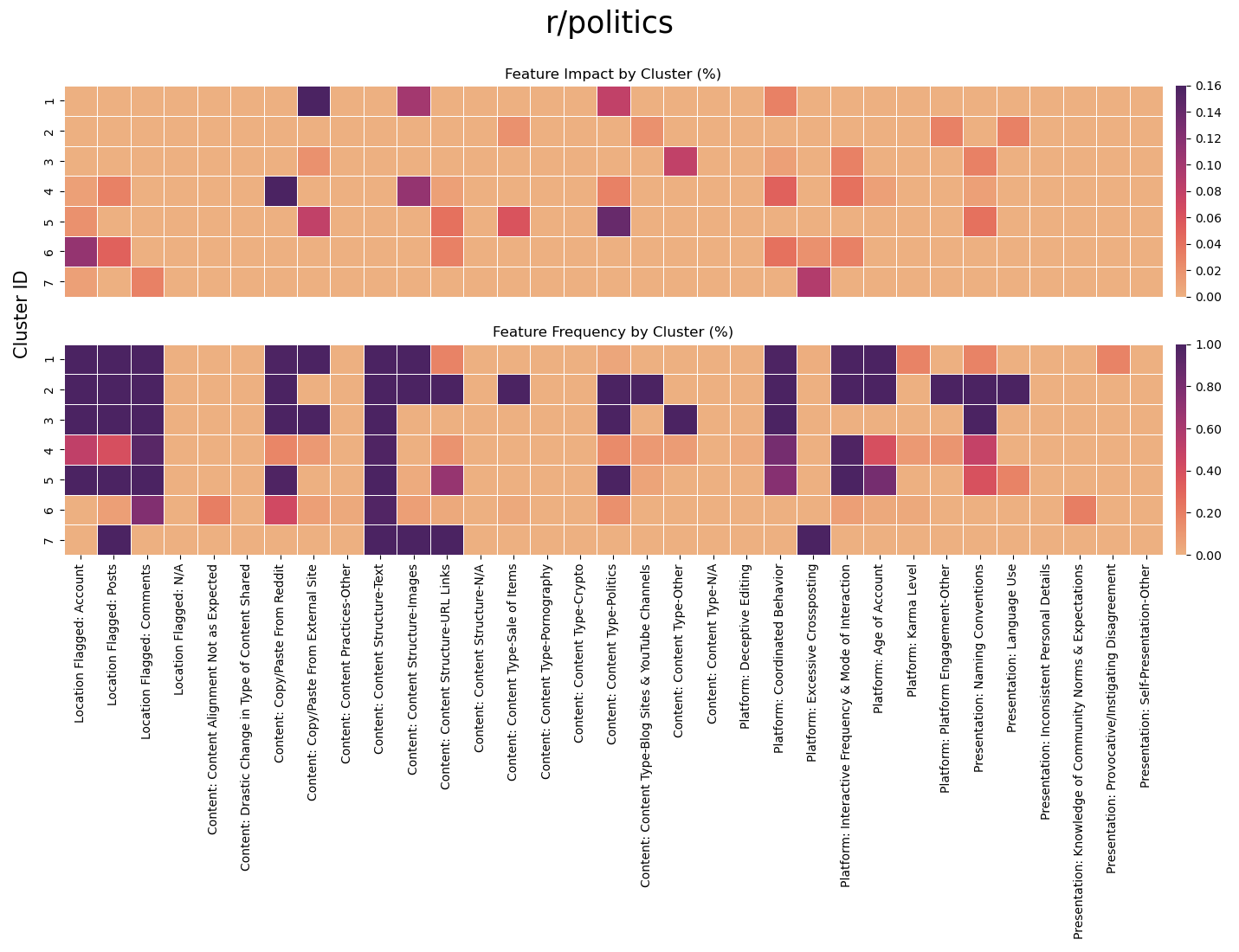}\par
\end{figure}

\begin{figure}[H]
\phantomsection\label{fig:D.4}
\raggedright\textbf{Figure D.4}\par\vspace{3pt}
\centering\includegraphics[width=0.8\linewidth]{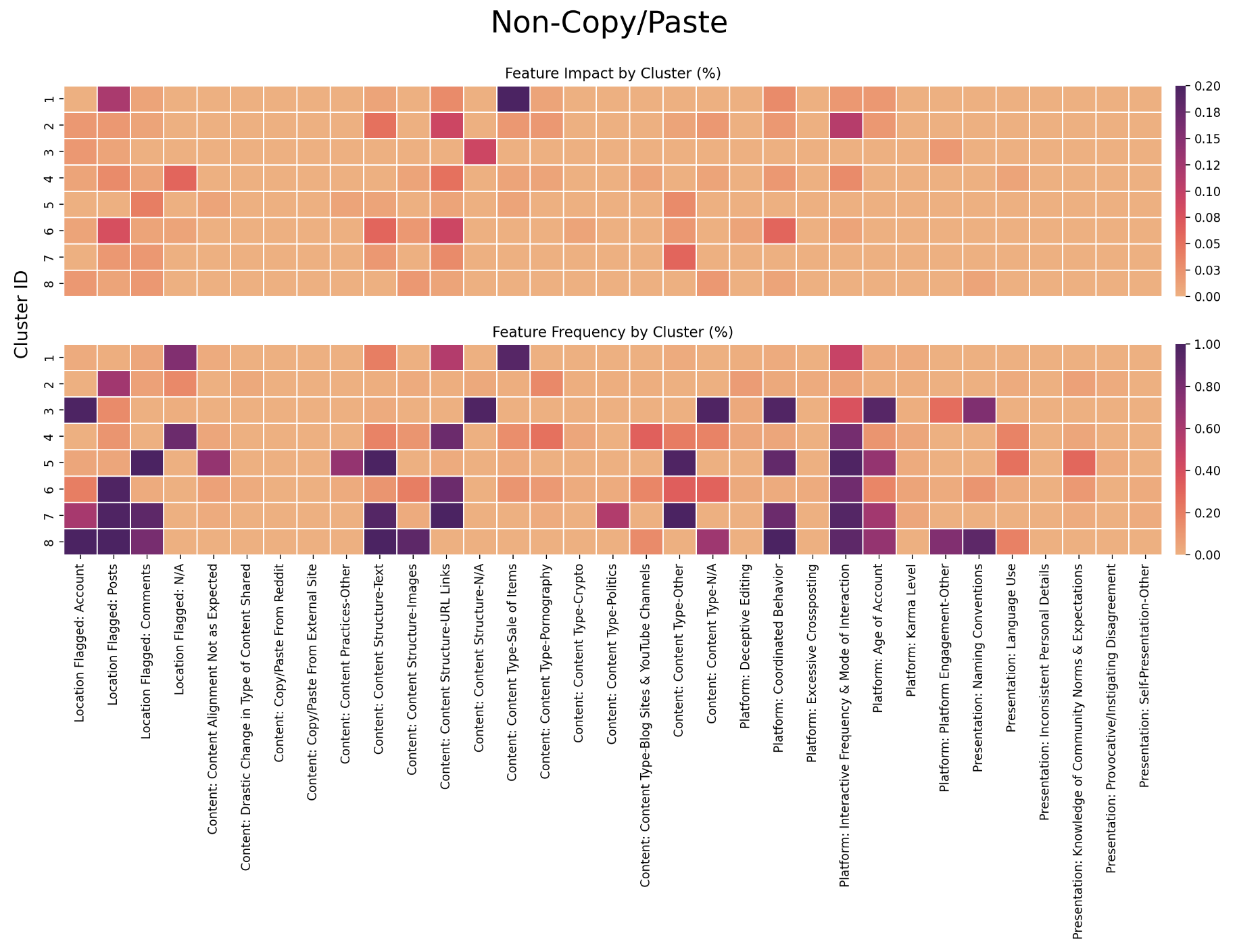}\par
\end{figure}

\FloatBarrier
\section*{Appendix E. Features Unique to Predominantly Suspended Clusters}\phantomsection\label{app:E}

Table E.1 lists features unique to predominantly suspended clusters across all subreddit samples. Although not every feature occurs in every cluster and frequency varies, content emerges as a problematic practice in four of the five samples.

\needspace{8\baselineskip}
{\small\renewcommand{\arraystretch}{1.25}\setlength{\tabcolsep}{5pt}
\noindent\begin{tabular}{|>{\raggedright\arraybackslash}p{\dimexpr 0.260\linewidth-2\tabcolsep-1.25\arrayrulewidth\relax}|>{\raggedright\arraybackslash}p{\dimexpr 0.740\linewidth-2\tabcolsep-1.25\arrayrulewidth\relax}|}
\multicolumn{2}{@{}l@{}}{\phantomsection\label{tab:E.1}\textbf{Table E.1.}}\\[1pt]
\hline
\textbf{Subreddit Sample Name} & \textbf{Features Unique to Suspended Clusters in Respective Subreddit} \\
\hline
AR & \emph{Content: Content Type-Crypto} \\
\hline
BPT & \emph{Content: Content Structure-URL Links,} \newline \emph{Content: Content Type-Other,} \newline \emph{Presentation: Naming} \emph{C}\emph{onventions} \\
\hline
MI & \emph{Content: Content Alignment Not as Expected,} \newline \emph{Content: Content Type-Pornography} \newline \emph{Presentation: Knowledge of} \emph{C}\emph{ommunity Norms and Expectations,} \newline \emph{Presentation: Provocative/Instigating Disagreement} \\
\hline
POL & \emph{Content: Content Alignment Not as Expected,} \newline \emph{Content: Content Type-Sale of Items,} \newline \emph{Presentation: Knowledge of} \emph{C}\emph{ommunity Norms and Expectations} \\
\hline
NC & \emph{No} \emph{Predominantly} \emph{Suspended Clusters} \\
\hline
\end{tabular}}\par\vspace{6pt}

\end{document}